\documentclass[a4paper,12pt]{article}
\usepackage[authoryear]{natbib}

\usepackage[a4paper,margin=2.5cm]{geometry}
\usepackage{setspace}
\usepackage{microtype}

\usepackage{amsmath,amssymb}
\usepackage{bbm}

\usepackage{graphicx}
\usepackage{booktabs}
\usepackage{caption}
\usepackage{xcolor}

\usepackage[hidelinks]{hyperref}
\hypersetup{
  pdftitle={What do Temporal Fusion Transformers learn from a New Keynesian economy?},
  pdfauthor={Hanfeng Chen, Maria Elena Filippin, Paolo Giudici, Alessandro Piergallini}
}

\graphicspath{{figures/}}


\newcommand\blfootnote[1]{%
  \begingroup
  \renewcommand\thefootnote{}\footnote{#1}%
  \addtocounter{footnote}{-1}%
  \endgroup
}

\begin{document}
\onehalfspacing

\title{What do Temporal Fusion Transformers learn from a New Keynesian economy?}

\author{\normalsize%
  Hanfeng Chen\thanks{National Institute of Economic Research.}\qquad
  Maria Elena Filippin\thanks{Central Bank of Ireland.}\qquad
  Paolo Giudici\thanks{University of Pavia, Department of Economics and Management.}\qquad
  Alessandro Piergallini\thanks{University of Pavia, Department of Computer Engineering.}%
}

\date{December 29, 2026}

\pagenumbering{roman}
\maketitle
\thispagestyle{empty}

\begin{abstract}
We use a New Keynesian model as a controlled environment to study whether a Temporal Fusion Transformer (TFT) can learn economically meaningful relationships from simulated data, and make accurate predictions. We simulate 10,000 artificial economies with heterogeneous structural parameters and shocks. We focus on natural-rate persistence, which most clearly separates well- and poorly predicted economies, and shift its distribution in the data-generating process. At every horizon, the TFT forecasts inflation in unseen economies more accurately than a persistence forecast, reducing RMSE by 10.9--22.6\%, and slightly more accurately than pooled linear regressions, by less than 3\%. Its interpretability measures are largely consistent with the simulated model. Natural-rate persistence is strongly associated with forecast accuracy, particularly among high-persistence economies, whereas cost-push persistence becomes more relevant within the low-persistence regime. The model explains the switch: inflation is more predictable when the shocks that move it last longer. The fitted neural networks follow the switch: permuting each parameter affects forecasts most in the environment where it matters. Supplying the structural parameters adds little to what a neural network infers from observed histories. These findings illustrate how model-based simulation can support the assessment of predictive performance and the economic relevance of TFT interpretability patterns.
\vspace{0.5cm}
\blfootnote{The views expressed in this paper are those of the authors and do not necessarily reflect those of the Central Bank of Ireland or the National Institute of Economic Research.}
\end{abstract}
\clearpage
\pagenumbering{arabic}

\newpage
\section{Introduction}
Inflation forecasting plays a central role in macroeconomic analysis and monetary-policy decisions. Understanding the mechanisms underlying inflation dynamics is particularly important when evaluating the ability of forecasting models to capture economically meaningful relationships. New Keynesian and Dynamic Stochastic General Equilibrium (DSGE) models provide a theoretical framework for studying the interactions between inflation, economic activity, monetary policy, and structural shocks \citep{woodford2003,gali2015,smetswouters2007}.

In parallel, machine learning methods have gained increasing attention in macroeconomic forecasting, offering flexible approaches to modeling complex relationships among economic variables. Previous studies have investigated their potential for improving inflation forecasts and broader macroeconomic predictions \citep{medeiros2021,gouletcoulombe2022}. However, predictive accuracy alone does not necessarily reveal which economic mechanisms a model has learned or how its performance depends on the characteristics of the underlying economy. Many of these methods work as black boxes, whereas a structural model such as the New Keynesian model makes its mechanisms explicit.  This distinction between prediction and economic interpretation remains particularly relevant when applying machine learning to structural economic problems \citep{mullainathan2017}.

Temporal Fusion Transformers (TFTs) provide a useful framework for investigating these questions by combining multi-horizon forecasting with internal interpretability mechanisms, including temporal attention and variable selection networks \citep{lim2021tft}. These components offer insights into how a model uses historical observations (attention) and explanatory variables (variable selection), although their importance measures should not be interpreted as causal effects. Whether attention weights provide reliable explanations is itself debated \citep{jain2019attention,wiegreffe2019attention}. With observed data, moreover, the true mechanism is unknown, so what these measures show cannot be checked. A controlled macroeconomic simulation provides an opportunity to examine these patterns in an environment where the data-generating process and structural parameters are known.

This paper uses a baseline New Keynesian model as a controlled environment to study whether a TFT can learn economically meaningful relationships from simulated macroeconomic data. Because the data-generating process and the structural parameters are known, this setting allows us to assess not only the forecasting performance of the TFT, but also whether the patterns it identifies are consistent with the economic mechanisms implied by the underlying model. More broadly, the analysis investigates whether the interpretability features of the TFT can provide reliable economic insights into which structural characteristics shape forecastability, and through which mechanisms these effects operate. The simulation thus tests these features where the true mechanisms are known, before they are used on observed data, where the mechanisms are unknown.

\begin{figure}[htbp]
    \centering
    \caption{Design of the study}
    \label{fig:visual_abstract}
    \includegraphics[width=\textwidth]{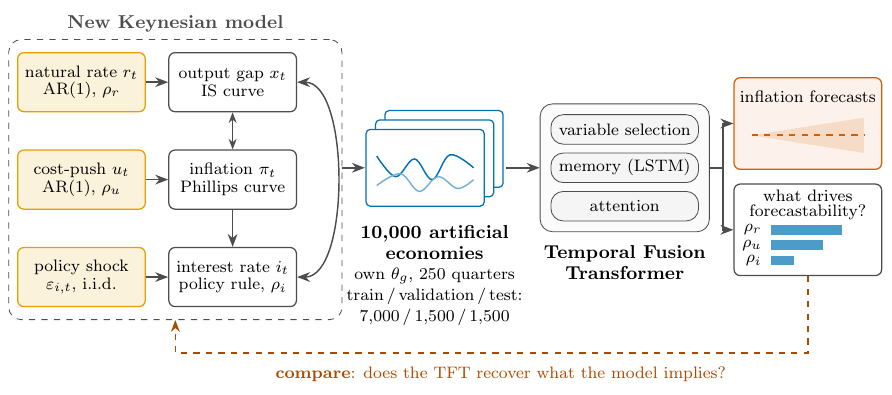}
    \vskip 1em
    \begin{minipage}{\textwidth}
        \footnotesize
        \textit{Note}: A New Keynesian model generates 10,000 artificial economies, each with its own structural parameters $\theta_g$. The TFT is trained, validated and tested on separate economies, and its forecasts and interpretability measures are compared with the mechanisms implied by the model. The bars are illustrative.
    \end{minipage}
\end{figure}

To investigate these questions, we generate a panel of 10,000 artificial economies with heterogeneous structural parameters and independent shock sequences. Forecasting experiments use the full panel, with an economy-level partition into training, validation, and test economies to assess generalization to previously unseen economies. The TFT is applied to multi-horizon inflation forecasting and compared with persistence and pooled linear regression benchmarks. A history-only TFT, retrained without the structural parameters, tests how much predictive information these parameters add to the observed histories. Beyond overall forecasting accuracy, we examine temporal attention, variable importance, and differences in predictability across economies. Figure~\ref{fig:visual_abstract} summarizes this design, from the structural model to the comparison between what the TFT learns and what the model implies. Among the structural characteristics, we focus on the persistence of the natural real interest rate, which most clearly separates well- and poorly predicted economies in the baseline, and ask whether its association with forecasting performance holds when its distribution is shifted in the data-generating process. A permutation exercise, which reassigns one persistence parameter at a time across economies, assesses how strongly the fitted models rely on the supplied parameters.

The TFT forecasts inflation in unseen economies more accurately than persistence at every horizon, reducing the root mean squared error (RMSE) by 10.9--22.6\%, and slightly more accurately than pooled linear regressions, by less than 3\%. Its interpretability measures are largely consistent with the model. Economies differ in predictability mainly through natural-rate persistence: inflation is more predictable where natural-rate shocks last longer. When natural-rate shocks die out quickly, cost-push persistence takes over. The model explains this switch, because inflation depends on expected future inflation and therefore responds more to shocks that last. The fitted networks follow the switch: permuting each parameter harms forecasts most in the environment where it matters. Supplying the structural parameters adds little to what the network infers from observed histories. Attention is harder to relate to the model, and its patterns are not stable across comparisons.

The paper relates to three strands of literature. First, it follows the tradition of using a structural model as a laboratory in which the truth is known, to test whether an empirical tool recovers it. This approach was used to assess structural VARs \citep{erceg2005,fernandezvillaverde2007abcs,chari2008svar}; we apply it to an interpretable deep learning forecaster. Second, it adds to the literature on machine learning for macroeconomic forecasting \citep{medeiros2021,gouletcoulombe2022}, where interpretability tools are increasingly used to explain what models learn \citep{buckmann2023workflow}. \citet{stempel2023whose} combine a New Keynesian model with a neural network, but use the model to generate training data for a network that is then applied to euro-area data, not to check what the network learns. Third, it relates to the evaluation of interpretability methods for time series \citep{ismail2020benchmarking,turbe2023evaluation}. Synthetic benchmarks typically place informative signals at known positions in the input. Here the truth is an economic mechanism that varies across 10,000 economies and can be shifted in a controlled way. To our knowledge, no study has used a structural macroeconomic model to check whether the built-in interpretability measures of a deep forecasting model recover known mechanisms.

The contribution lies in combining a controlled structural macroeconomic environment with a systematic assessment of TFT forecasting performance and interpretability. Rather than introducing a new forecasting architecture, the analysis investigates how the characteristics of the underlying economy are associated with the predictive behavior of an established deep learning model. This approach provides a basis for evaluating both the potential forecasting advantages of TFTs and the economic relevance of the patterns identified by their interpretability mechanisms.

The remainder of the paper is organized as follows. Section~\ref{sec:nk} presents the New Keynesian model and the simulation. Section~\ref{sec:tft} describes the TFT and the forecasting setup. Section~\ref{sec:application_inflation} applies the TFT to inflation, and Section~\ref{sec:conclusion} concludes.

\section{A New Keynesian model} \label{sec:nk}
The model follows the standard New Keynesian framework \citep{woodford2003,gali2015} and has five variables: three endogenous variables (the output gap, inflation, and the nominal interest rate) and two exogenous states (the natural real interest rate and a cost-push disturbance). Table~\ref{tab:variables} lists the notation, including the three structural shocks that drive the economy.

\begin{table}[htbp]
    \centering
    \caption{Model variables and structural shocks}
    \label{tab:variables}
    \begin{tabular}{ll}
    \toprule \toprule
    Symbol & Interpretation \\
    \midrule
    \multicolumn{2}{l}{\textit{Panel A: Variables}} \\
    $x_t$ & Output gap \\
    $\pi_t$ & Inflation \\
    $i_t$ & Nominal interest rate \\
    $r_t$ & Natural real interest rate (exogenous state) \\
    $u_t$ & Cost-push disturbance (exogenous state) \\
    \midrule
    \multicolumn{2}{l}{\textit{Panel B: Structural shocks}} \\
    $\varepsilon_{i,t}$ & Monetary-policy shock \\
    $\varepsilon_{r,t}$ & Innovation to the natural rate \\
    $\varepsilon_{u,t}$ & Innovation to the cost-push disturbance \\
    \bottomrule
    \end{tabular}
\end{table}

The model is:
\begin{align}
    x_t &= E_t x_{t+1} - \frac{1}{\sigma} \left(i_t - E_t \pi_{t+1} - r_t\right), \label{eq:is} \\
    \pi_t &= \beta E_t \pi_{t+1} + \kappa x_t + u_t, \label{eq:nkpc} \\
    i_t &= \rho_i i_{t-1} + (1-\rho_i)(\phi_\pi \pi_t + \phi_x x_t) + \varepsilon_{i,t}, \label{eq:rule} \\
    r_t &= \rho_r r_{t-1} + \varepsilon_{r,t}, \label{eq:rn} \\
    u_t &= \rho_u u_{t-1} + \varepsilon_{u,t}. \label{eq:u}
\end{align}
The shocks $\varepsilon_{i,t}$, $\varepsilon_{r,t}$, and $\varepsilon_{u,t}$ are mutually independent i.i.d.\ Gaussian innovations with mean zero and standard deviations $\sigma_i$, $\sigma_r$, and $\sigma_u$, so the model is linear and Gaussian.

Equation~\eqref{eq:is} is the intertemporal IS curve: the output gap depends on expected future output and on the ex-ante real interest rate relative to the natural rate. Equation~\eqref{eq:nkpc} is the New Keynesian Phillips curve: inflation depends on expected future inflation, the output gap, and the
cost-push disturbance. Equation~\eqref{eq:rule} is the monetary-policy rule: the nominal interest rate responds to inflation and the output gap, with interest-rate smoothing. The parameter $\phi_\pi$ controls the strength of the inflation response, while $\phi_x$ controls the output-gap response.
Equations~\eqref{eq:rn} and~\eqref{eq:u} specify the natural rate and the cost-push disturbance as persistent AR(1) processes.

The model is cast in first-order form and solved with the QZ (generalized Schur) method of  \cite{klein2000}. A parameter vector is determinate when the number of stable generalized eigenvalues equals the number of predetermined variables. In that case the solution is the reduced-form transition
\[
  y_t = A(\theta)\, y_{t-1} + B(\theta)\, \varepsilon_t,
  \qquad
  y_t = (x_t, \pi_t, i_t, r_t, u_t)', \quad
  \varepsilon_t = (\varepsilon_{i,t}, \varepsilon_{r,t}, \varepsilon_{u,t})',
\]
where $\theta = (\kappa, \phi_\pi, \phi_x, \rho_i, \rho_r, \rho_u, \sigma_i, \sigma_r, \sigma_u)'$ collects the structural parameters other than $\beta$ and $\sigma$, which are fixed at their baseline values (Table~\ref{tab:calibration}). Parameter draws that violate the determinacy condition are rejected (Section~\ref{sec:simulated}).

The calibration is quarterly: one period corresponds to one quarter, and $\beta = 0.99$ implies a steady-state annualized real interest rate of about 4 percent. Table~\ref{tab:calibration} reports the baseline values.

\begin{table}[htbp]
    \centering
    \caption{Baseline parameter values}
    \label{tab:calibration}
    \begin{tabular}{lrl}
    \toprule \toprule
    Parameter & Baseline value & Interpretation \\
    \midrule
    $\beta$ & 0.99 & Discount factor \\
    $\sigma$ & 1.00 & Inverse of the intertemporal elasticity of substitution \\
    $\kappa$ & 0.10 & Phillips-curve slope \\
    $\phi_\pi$ & 1.50 & Policy response to inflation \\
    $\phi_x$ & 0.50 & Policy response to the output gap \\
    $\rho_i$ & 0.70 & Interest-rate smoothing \\
    $\rho_r$ & 0.80 & Persistence of the natural rate \\
    $\rho_u$ & 0.50 & Persistence of the cost-push disturbance \\
    $\sigma_i$ & 0.0025 & Standard deviation of monetary-policy shocks \\
    $\sigma_r$ & 0.0050 & Standard deviation of natural-rate shocks \\
    $\sigma_u$ & 0.0050 & Standard deviation of cost-push shocks \\
    \bottomrule
    \end{tabular}
\end{table}

\subsection{Simulation model}
\label{sec:simulated}
The simulation creates $N=10{,}000$ artificial economies. For each economy $g$, a structural parameter vector $\theta_g$ is drawn from the distributions in Table~\ref{tab:priors}. The discount factor $\beta$ and the inverse intertemporal elasticity of substitution $\sigma$ are fixed at their baseline values; the other parameters vary across economies. All draws are independent across parameters and across economies. The Gamma and Beta distributions are parameterized by the mean and standard deviation shown in the table. The Inverse-Gamma distributions have shape parameter $6$ and scale parameter equal
to five times the mean, which implies a standard deviation of half the mean.

Only parameter draws that imply a determinate equilibrium are kept: candidate vectors are proposed until $10{,}000$ determinate economies are collected. In the current dataset, 10,069 candidate parameter vectors were proposed and 69 were rejected, a rejection rate of about 0.7 percent.

Each retained economy is simulated for $T=250$ periods. Within an economy, the structural parameters are fixed for all periods; the time variation comes from the sequence of monetary-policy, natural-rate, and cost-push shocks. The initial state of each economy is drawn from the model's unconditional (stationary) distribution, which makes a burn-in period unnecessary. The system is then iterated forward for 250 periods using the reduced-form transition of Section~\ref{sec:nk}.

\begin{table}[htbp]
    \centering
    \caption{Distributions of the parameters varied across simulated economies}
    \label{tab:priors}
    \begin{tabular}{llrr}
    \toprule \toprule
    Parameter & Distribution & Mean & Std.\ dev. \\
    \midrule
    $\kappa$ & Gamma & 0.10 & 0.05 \\
    $\phi_\pi$ & Gamma & 1.50 & 0.25 \\
    $\phi_x$ & Gamma & 0.50 & 0.25 \\
    $\rho_i$ & Beta & 0.70 & 0.10 \\
    $\rho_r$ & Beta & 0.80 & 0.10 \\
    $\rho_u$ & Beta & 0.50 & 0.15 \\
    $\sigma_i$ & Inverse-Gamma & 0.0025 & 0.00125 \\
    $\sigma_r$ & Inverse-Gamma & 0.0050 & 0.0025 \\
    $\sigma_u$ & Inverse-Gamma & 0.0050 & 0.0025 \\
    \bottomrule
    \end{tabular}
\end{table}

The simulation is reproducible: a single master seed, recorded in the dataset manifest, spawns independent random-number streams for the parameter draws and for each economy. The observed series are
\[
  x_t,\qquad \pi_t,\qquad i_t.
\]
No measurement error is added: the observed series are the exact model outcomes. The natural rate and the cost-push disturbance are part of the model dynamics, but they are treated as latent variables rather than observed series in the final dataset.

The simulated panel comprises 10,000 economies, each observed over 250 periods, for a total of 2,500,000 observations. Each economy is identified by a unique index, while the time index ranges from 0 to 249.
For each economy, the parameter values are constant across its 250 rows. The output gap, inflation, and interest rate vary over time as the shocks hit the economy. Thus the dataset combines cross-sectional variation in structural parameters across economies with time-series variation in macroeconomic outcomes within each economy.

The observed series are stored in percent, that is, model units multiplied by 100; inflation and the interest rate are quarterly rates, not annualized. The structural parameters are stored in their natural model units, so, for example, $\sigma_i = 0.0025$ corresponds to monetary-policy shocks with a standard deviation of 0.25 percent.

This simulation is a controlled baseline. Because the model is linear and Gaussian, it provides a clean environment for checking whether later empirical or machine-learning steps can recover the model-implied relationships between parameters, shocks, and observable macroeconomic dynamics.

\section{Temporal Fusion Transformers} \label{sec:tft}
Temporal Fusion Transformers (TFT), introduced by~\cite{lim2021tft}, are increasingly used for time-series forecasting \citep{lim2021deepts,chen2023ltsf} and have become popular in several applications (see e.g., \citealp{huang2020dlinfinance,kelly2023financialml}). Temporal continuous variables are first rescaled through learned prescalers, while categorical variables are mapped to dense embeddings, producing a unified representation in a latent space of dimension $d_{\text{model}}$.

\begin{figure}[htbp]
    \centering
    \caption{Architecture of the TFT}
    \label{fig:tft_architecture}
    \includegraphics[width=\textwidth]{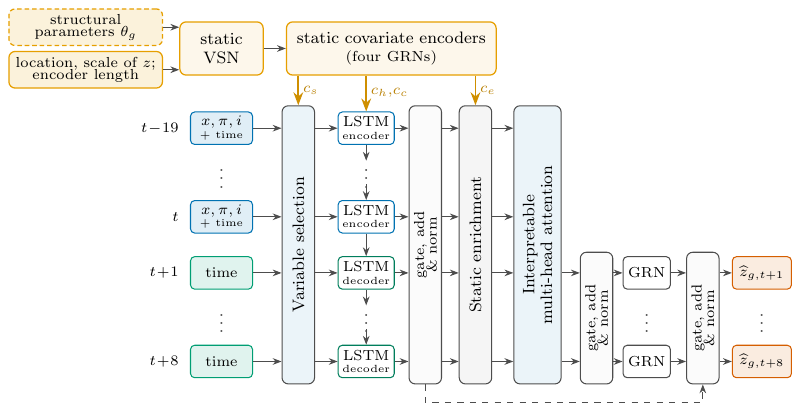}
    \vskip 1em
    \begin{minipage}{\textwidth}
        \footnotesize
        \textit{Note}: Adapted from \citet{lim2021tft}, for economy $g$ and forecast origin $t$. Information flows from left to right, and each row is a quarter. The static covariates are $\theta_g$, the location and scale of $z$, and the encoder length; $c_s$, $c_h$, $c_c$ and $c_e$ are the context vectors computed from them. The history-only TFT of Section~\ref{sec:structural_ablation} omits $\theta_g$ (dashed box). VSN: variable selection network; GRN: gated residual network; gate, add \& norm: gated skip connection. The dashed line skips the attention block.
    \end{minipage}
\end{figure}

A key component of TFT is the variable selection mechanism (Figure~\ref{fig:tft_architecture}), applied separately to encoder (observed inputs) and decoder (known future inputs). In our setting, the encoder inputs are the output gap, inflation and the nominal interest rate, together with the absolute and relative time indices, while the decoder inputs are only the two time indices, which are known at the forecast origin. At each time step, the model assigns importance weights to individual variables and computes a weighted combination of transformed features, enabling feature selection and improving interpretability. These selection weights are the variable importance measures analyzed in Section~\ref{sec:interpretability}.

Static covariates are processed through gated residual networks to produce context vectors that condition multiple components of the model. In our setting, the static covariates are the structural parameters $\theta_g$ of each economy, the location and scale of the target within the encoder window, which the target normalization introduces, and the encoder length. After a static variable selection network, four static covariate encoders produce the context vectors $c_s$, $c_h$, $c_c$ and $c_e$. In particular, $c_s$ conditions the selection of the temporal variables, $c_h$ and $c_c$ initialize the hidden and cell states of the Long Short-Term Memory (LSTM) encoder, and $c_e$ enriches the temporal features, allowing interactions between time-invariant and time-varying information. Temporal dependencies are modeled through an LSTM-based encoder and decoder, capturing local dynamics: the encoder processes the observed quarters and the decoder continues over the forecast quarters. The resulting temporal features are further processed through gating mechanisms, residual connections, and normalization layers, which regulate information flow and improve training stability.

In addition to their predictive capabilities, transformer models pose significant challenges in terms of transparency, reliability, and regulatory compliance \citep{eu2024aiact}. The TFT incorporates an interpretable self-attention mechanism designed to provide insights into temporal dependencies \citep{lim2021tft}. In the mechanism, long-range dependencies are captured using an interpretable multi-head self-attention mechanism, which allows the prediction to focus on the most relevant past time steps.

Formally, let $X \in \mathbb{R}^{L \times d_{\text{model}}}$ denote the matrix of temporal features over the observed and forecast quarters, where $L$ is the number of time steps. Attention queries, keys, and values are obtained via linear projections:
\begin{equation}
    Q = X W_Q, \quad K = X W_K, \quad V = X W_V,
\end{equation}
with $(W_Q, W_K) \in \mathbb{R}^{d_{\text{model}} \times d_{\text{attn}}}$ and $W_V \in \mathbb{R}^{d_{\text{model}} \times d_V}$, where $d_{\text{attn}} = d_{\text{model}} / H$ and $H$ is the number of attention heads. Attention weights are computed via scaled dot-product attention:
\begin{equation}
    A(Q, K) = \text{softmax}\!\left( \frac{Q K^\top}{\sqrt{d_{\text{attn}}}} \right),
\end{equation}
and the corresponding output is:
\begin{equation}
    \text{Attention}(Q, K, V) = A(Q, K) V.
\end{equation}

Interpretability is achieved through a modified multi-head attention mechanism in which value projections are shared across heads. The attention weights are averaged:
\begin{equation}
    \tilde{A}(Q, K) = \frac{1}{H} \sum_{h=1}^{H} \text{softmax}\!\left(\frac{Q W_Q^{(h)} (K W_K^{(h)})^\top}{\sqrt{d_{\text{attn}}}}\right),
\end{equation}
and the final output is given by:
\begin{equation}
    \text{InterpretableMultiHead}(Q, K, V) = \tilde{A}(Q, K) \, V W_V.
\end{equation}
This allows the aggregated attention weights $\tilde{A}(Q,K)$ to be directly interpreted as measures of temporal importance. Nevertheless, the extent to which attention weights provide reliable explanations remains debated \citep{jain2019attention,wiegreffe2019attention}. After attention, a gated residual network processes each forecast quarter, and the output layer produces quantile forecasts for each horizon; the median is the point forecast (Figure~\ref{fig:tft_architecture}).

In this paper, the TFT is trained on the simulated data as a predictive model capable of approximating the dynamics generated by the structural model. The first objective is to determine whether, by observing the past history of the macroeconomic variables and the structural parameters of an economy, the model can accurately predict the future evolution of the variables of interest. The second is to examine whether the patterns identified by its interpretability mechanisms are consistent with the economic mechanisms implied by the structural model. A central aspect of the experiment is generalization to economies that were not observed during training. For this reason, the data split is not performed at the level of individual time observations, but rather at the level of simulated economies.

\subsection{Dataset and forecasting setup}
The forecasting dataset has a panel structure, with each simulated economy identified by an index $g$ and each observation by a time index $t$. The observed macroeconomic variables are the output gap $x_{g,t}$, inflation $\pi_{g,t}$, and the nominal interest rate $i_{g,t}$. Each economy is also characterized by a vector of nine time-invariant structural parameters, $\theta_g$, as described in Table~\ref{tab:priors}. The forecasting model can therefore exploit both the temporal dynamics of the observed variables and the structural heterogeneity across economies.

The baseline panel consists of 10,000 simulated economies, each observed over 250 quarters. Using a fixed random seed of 42, the economies are randomly assigned to the training (70\%), validation (15\%), and test (15\%) samples, corresponding to 7,000, 1,500, and 1,500 economies, respectively. All observations belonging to the same economy are assigned to a single sample to prevent information leakage across partitions.

The forecasting exercise is based on rolling windows comprising 20 quarters of historical observations and a forecast horizon of eight quarters, resulting in 223 forecasting windows per economy. This yields a total of 1,561,000 training windows and 334,500 windows in each of the validation and test samples. We retain the checkpoint with the lowest validation loss. We use held-out test economies for forecast comparisons, the analysis of heterogeneity and the interpretation of fitted networks. At each horizon we match all forecasts by economy and origin. Interpretation weights are computed on the balanced subsample described below.

Given the observed macroeconomic history $\mathcal{H}_{g,t}$ and the structural parameters $\theta_g$, the TFT predicts the future value of a target variable $z \in \{x, \pi, i\}$ according to
\[
\widehat{z}_{g,t+h}=f(\mathcal{H}_{g,t},\theta_g),
\]
where $h=1,\ldots,8$ denotes the forecasting horizon in quarters.

\section{Application to inflation} \label{sec:application_inflation}
This section applies the TFT to the simulated panel of Section~\ref{sec:simulated}, with inflation as the forecasting target. The dependent variable is future inflation, denoted by $\pi_{g,t+h}$, where $g$ identifies the simulated economy and $h$ represents the forecasting horizon. The observed variables $x_{g,t}$, $\pi_{g,t}$, and $i_{g,t}$ are used as dynamic information available within the historical window, while the structural parameters of the economy are used as static covariates. Starting with inflation is a natural choice because inflation is one of the central variables of the New Keynesian model and is directly related both to output-gap dynamics and to the monetary-policy rule. Subsequently, the comparison can be extended to the other targets to assess whether the model's behavior changes when the dependent variable becomes $x$ or $i$.

The full TFT produces forecasts for all eight horizons in a single pass. We use a hidden size of 32, four attention heads, a continuous hidden size of 16 and a dropout rate of 0.10. We train with Adam for up to five epochs using batches of 256 windows and an initial learning rate of 0.003. The model minimizes quantile loss and we use the predicted median for point forecasts. Inflation is standardized using the observations in each encoder window.

\subsection{Interpretability of the TFT} \label{sec:interpretability}
The first part of the analysis concerns the internal interpretability of the TFT. In particular, we consider the information produced by the temporal attention mechanism and by the variable selection networks. These quantities should not be interpreted as causal effects of the regressors, but rather as indicators of how the network internally uses the available inputs when constructing its forecasts. For each of the 1,500 test economies, we use two distinct forecast origins to summarize attention and variable selection. This gives each economy equal representation in the 3,000 interpretation windows. Attention refers to the first forecast quarter. We normalize selection weights separately within the static, encoder and decoder blocks.

\begin{figure}[htbp]
    \centering
    \caption{Average TFT encoder attention}
    \label{fig:tft_attention_pi}
    \includegraphics[width=1\textwidth]{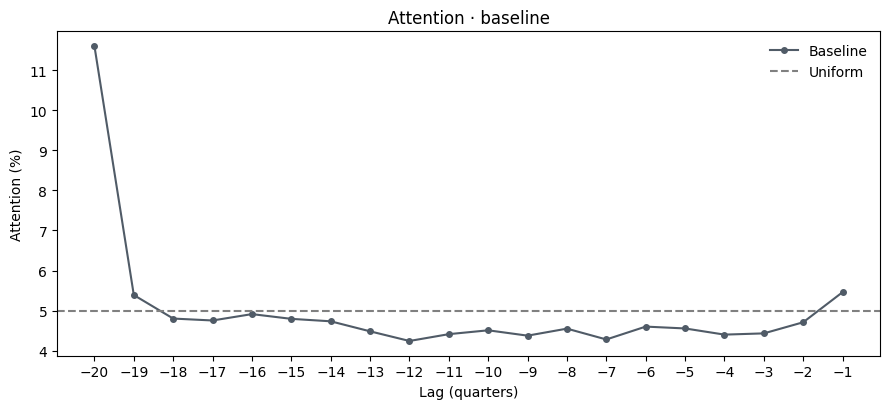}
    \vskip 1em
    \begin{minipage}{\textwidth}
        \footnotesize
        \textit{Note}: The dashed line represents the uniform-attention benchmark of 5\%.
    \end{minipage}
\end{figure}

Figure~\ref{fig:tft_attention_pi} indexes the encoder relative to the first target quarter $t+1$. Lag $-1$ denotes the last observation at $t$ and lag $-20$ denotes $t-19$. Uniform attention would assign 5\% to each observation. The oldest observation receives 11.60\% of attention, compared with 5.46\% for the most recent observation. The five oldest quarters together receive 31.46\%, above the uniform reference of 25\%. This concentration at the boundary of the window leaves open whether a shorter encoder would change forecast accuracy.

\begin{figure}[htbp]
    \centering
    \caption{Importance of the static variables in the TFT}
    \label{fig:tft_static_importance_pi}
    \includegraphics[width=0.75\textwidth]{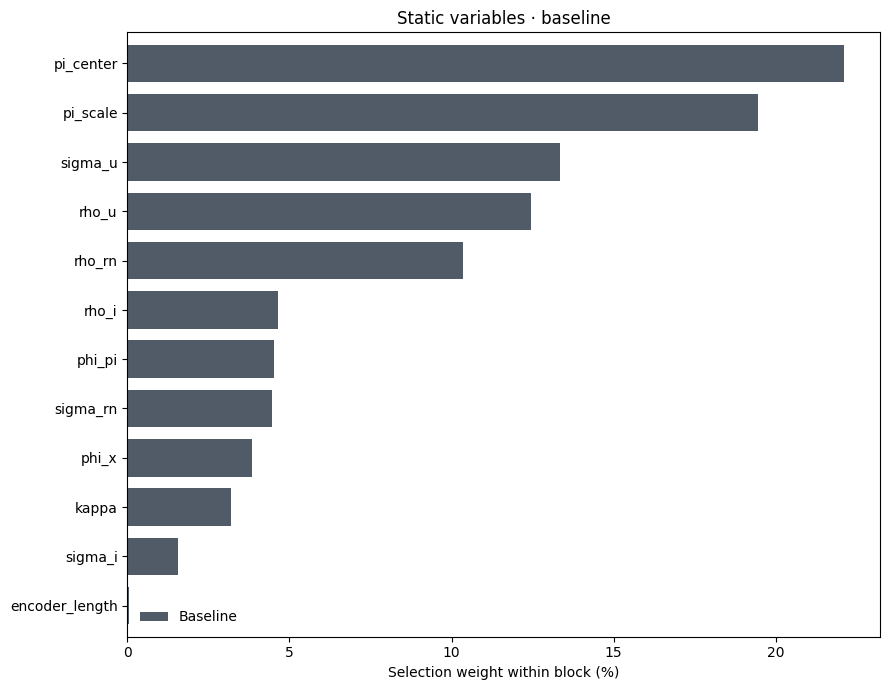}
\end{figure}

Figure~\ref{fig:tft_static_importance_pi} reports the importance assigned by the TFT to the static variables. The two most influential variables are \texttt{pi\_center} and \texttt{pi\_scale}, which are technical quantities introduced by the target-normalization procedure. They describe the location and scale of inflation within each encoder window and therefore should not be interpreted as structural economic determinants. Among the structural parameters, the standard deviation of the cost-push innovation $\sigma_u$ receives the largest weight (13.34\%), followed by cost-push persistence $\rho_u$ (12.45\%) and natural-rate persistence $\rho_r$ (10.37\%). This ranking is consistent with the model: the cost-push disturbance enters the Phillips curve directly, equation~\eqref{eq:nkpc}, while the natural rate reaches inflation only through the output gap, scaled by the Phillips-curve slope $\kappa$. The figures use \texttt{rho\_rn} and \texttt{sigma\_rn} for $\rho_r$ and $\sigma_r$.

\begin{figure}[htbp]
    \centering
    \caption{Importance of the encoder variables in the TFT}
    \label{fig:tft_encoder_importance_pi}
    \includegraphics[width=0.75\textwidth]{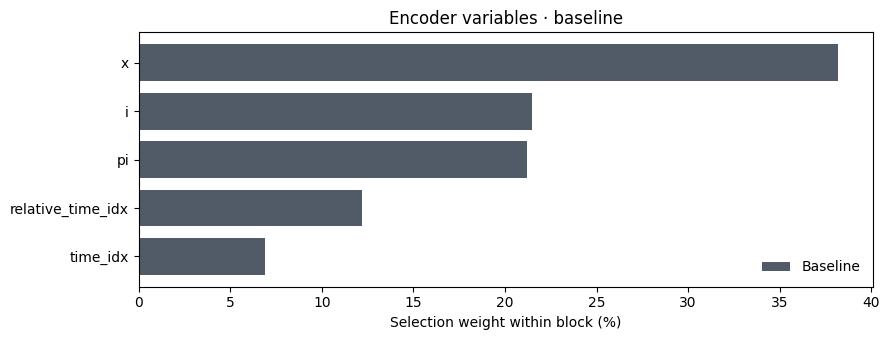}
\end{figure}

The output gap receives the largest encoder weight (38.16\%), followed by the nominal interest rate (21.50\%) and inflation (21.23\%). The time indices account for the remainder (Figure~\ref{fig:tft_encoder_importance_pi}).

\begin{figure}[htbp]
    \centering
    \caption{Importance of the decoder variables in the TFT}
    \label{fig:tft_decoder_importance_pi}
    \includegraphics[width=0.75\textwidth]{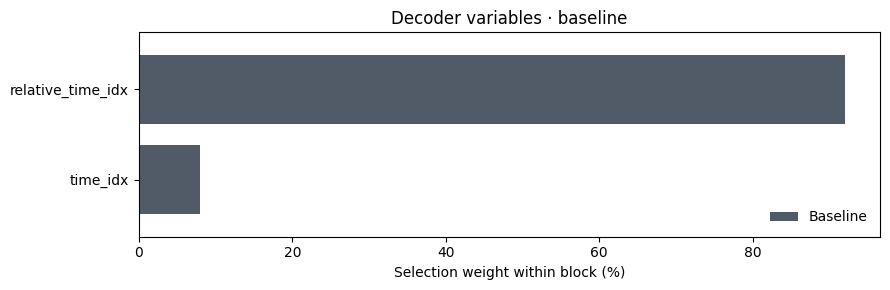}
\end{figure}

The decoder receives only the two time indices known at the forecast origin. The relative time index accounts for 91.97\% of its selection weight and the absolute index for 8.03\% (Figure~\ref{fig:tft_decoder_importance_pi}). This configuration is consistent with a genuine forecasting exercise, since future values of $x$, $\pi$, and $i$ are not available when predictions are generated. Including them among the decoder inputs would introduce information leakage. The dominance of the relative time index reflects the restricted set of available decoder inputs.

\subsection{Heterogeneity across economies} \label{sec:heterogeneity}
While the attention and variable selection weights provide insights into how the TFT processes the available information, an additional aspect of interest concerns the extent to which its forecasting performance varies across simulated economies.

To account for differences in inflation volatility, we normalize forecast errors within each economy. For each economy $g$ and horizon $h$, let $s_{g,h}$ be the sample standard deviation of inflation across the 223 target quarters associated with the common set of forecast origins $\mathcal T$. We compute the normalized root mean squared error (NRMSE)
\[
\mathrm{NRMSE}_{g,h}=\frac{\sqrt{\frac{1}{223}\sum_{t\in\mathcal T}(\pi_{g,t+h}-\widehat\pi_{g,t+h})^2}}{s_{g,h}},
\qquad
\overline{\mathrm{NRMSE}}_g=\frac18\sum_{h=1}^8\mathrm{NRMSE}_{g,h}.
\]
A value of one at a given horizon means that the forecast RMSE equals the sample standard deviation of inflation at that horizon.

\begin{figure}[htbp]
    \centering
    \caption{Ranked average NRMSE across baseline test economies}
    \label{fig:ranked_nrmse_economies_pi}
    \includegraphics[width=0.82\textwidth]{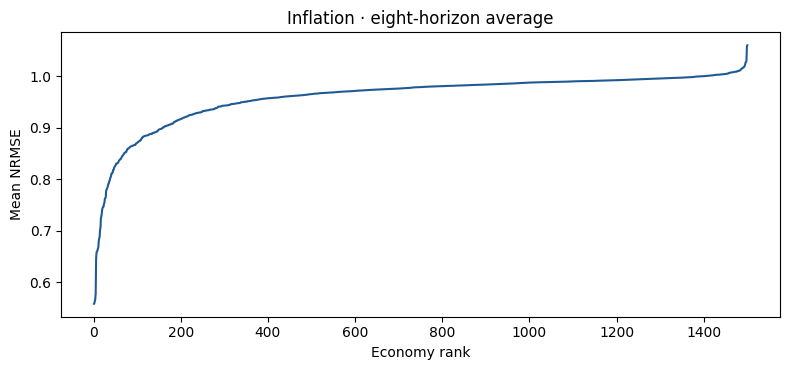}
    \vskip 1em
    \begin{minipage}{\textwidth}
        \footnotesize
        \textit{Note}: Economies are ranked from lowest to highest average NRMSE over the eight horizons.
    \end{minipage}
\end{figure}

Figure~\ref{fig:ranked_nrmse_economies_pi} ranks the 1,500 baseline test economies by their eight-horizon average. The mean score is 0.96059. The lowest quintile averages 0.8743, compared with 0.9761 in the middle three quintiles and 1.0003 in the highest quintile.

\begin{figure}[htbp]
    \centering
    \caption{Distribution of one-quarter NRMSE across baseline test economies}
    \label{fig:hist_nrmse_economies_pi_h1}
    \includegraphics[width=0.82\textwidth]{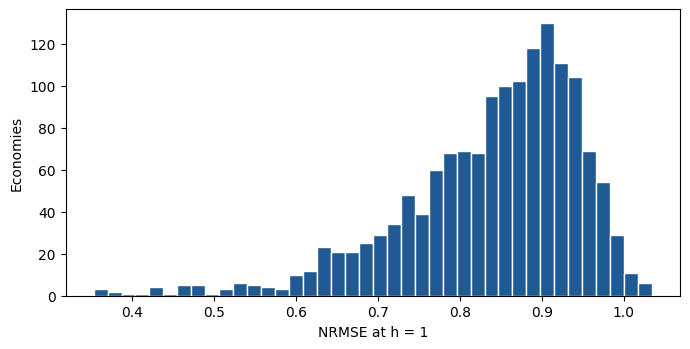}
\end{figure}

At one quarter, the mean NRMSE is 0.83838. Figure~\ref{fig:hist_nrmse_economies_pi_h1} shows how this short-horizon measure varies across the same test economies.

\begin{figure}[htbp]
    \centering
    \caption{Observed and predicted inflation: best-predicted economy}
    \label{fig:true_pred_best_pi}
    \includegraphics[width=0.82\textwidth]{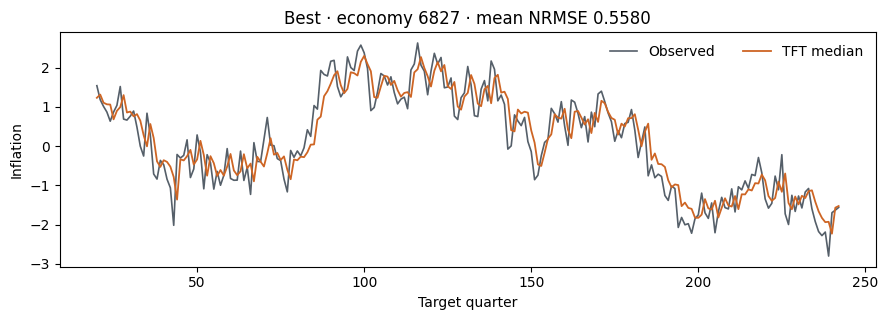}
    \vskip 1em
    \begin{minipage}{\textwidth}
        \footnotesize
        \textit{Note}: One-quarter forecasts for Economy 6827.
    \end{minipage}
\end{figure}

\begin{figure}[htbp]
    \centering
    \caption{Observed and predicted inflation: middle-ranked example}
    \label{fig:true_pred_median_pi}
    \includegraphics[width=0.82\textwidth]{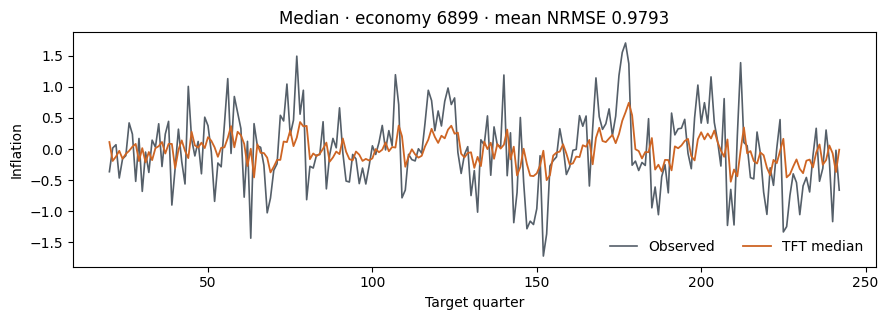}
    \vskip 1em
    \begin{minipage}{\textwidth}
        \footnotesize
        \textit{Note}: One-quarter forecasts for Economy 6899.
    \end{minipage}
\end{figure}

\begin{figure}[htbp]
    \centering
    \caption{Observed and predicted inflation: worst-predicted economy}
    \label{fig:true_pred_worst_pi}
    \includegraphics[width=0.82\textwidth]{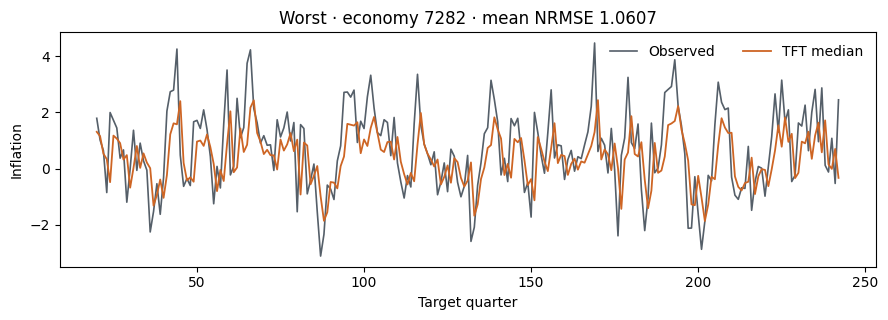}
    \vskip 1em
    \begin{minipage}{\textwidth}
        \footnotesize
        \textit{Note}: One-quarter forecasts for Economy 7282.
    \end{minipage}
\end{figure}

Figures~\ref{fig:true_pred_best_pi}--\ref{fig:true_pred_worst_pi} show one-quarter forecasts for economies ranked first, 751st and last by their eight-horizon average. We use the upper of the two central ranks as the middle example. Economy 6827 has the lowest average NRMSE (0.55801) and a one-quarter NRMSE of 0.38104. Its inflation series has a first-order sample autocorrelation of 0.914. Economy 6899 has an average NRMSE of 0.97933 and a one-quarter NRMSE of 0.89376. Economy 7282 ranks last on average (1.06074), yet its one-quarter NRMSE of 0.86755 is lower than that of economy 6899. The ordering over eight horizons can therefore differ from the ordering visible in the one-quarter forecasts.

This analysis highlights that the evaluation of the TFT should not rely solely on an overall average forecasting metric. Even after normalizing the forecast error by the variability of the target, meaningful heterogeneity remains across simulated economies. Since the economies differ both in their structural parameters and in the properties of their inflation dynamics, it is important to investigate performance at the economy level as well.

Having observed that TFT forecasting performance varies across simulated economies, we next investigate whether economies characterized by relatively good or poor forecasts also differ in their underlying structural characteristics. Economies are classified according to their average NRMSE across forecast horizons. Specifically, economies belonging to the bottom 20\% of the average NRMSE distribution are classified as \textit{best predicted}, whereas those belonging to the top 20\% are classified as \textit{worst predicted}. The remaining economies form an intermediate group. In the test sample, this results in 300 best-predicted
economies, 900 intermediate economies, and 300 worst-predicted economies.

\begin{figure}[htbp]
    \centering
    \caption{Standardized differences between worst- and best-predicted economies}
    \label{fig:best_worst_characteristics_pi}
    \includegraphics[width=0.82\textwidth]{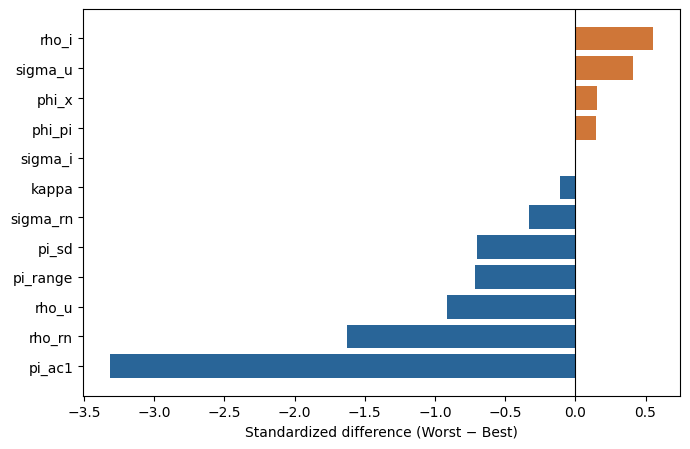}
    \vskip 1em
    \begin{minipage}{\textwidth}
        \footnotesize
        \textit{Note}: Negative values indicate characteristics that are higher among the best-predicted economies.
    \end{minipage}
\end{figure}

\begin{figure}[htbp]
    \centering
    \caption{Distribution of natural-rate persistence across TFT forecast-performance groups}
    \label{fig:rho_r_groups_pi}
    \includegraphics[width=0.72\textwidth]{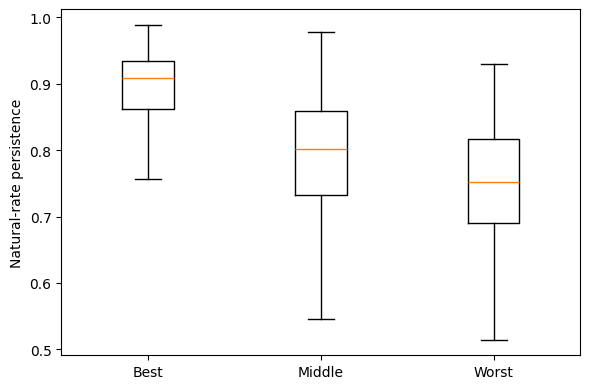}
\end{figure}

Figure~\ref{fig:best_worst_characteristics_pi} reports standardized differences between the worst- and best-predicted groups. The differences are computed as the characteristics of the worst-predicted economies minus those of the best-predicted economies. Therefore, positive values indicate characteristics that are higher in the worst-predicted group, whereas negative values indicate characteristics that are higher in the best-predicted group. We divide each difference in means by the square root of the average of the two within-group variances. Among structural parameters, natural-rate persistence shows the largest standardized difference ($-1.6281$). Mean $\rho_r$ is 0.8868 in the best group and 0.7495 in the worst. Mean $\rho_u$ falls from 0.5448 to 0.4018 ($-0.9146$). The worst group has higher mean $\rho_i$ and $\sigma_u$, with standardized differences of 0.5523 and 0.4139. Figure~\ref{fig:rho_r_groups_pi} shows the overlap in natural-rate persistence across the three groups. The intermediate group has mean $\rho_r=0.7903$.

The mean within-economy standard deviation of inflation over all 250 quarters is 1.8097 in the best group and 0.8792 in the worst. This descriptive statistic uses the full series. The NRMSE denominator uses the 223 targets at each horizon. A smaller normalized error can thus coexist with a larger error in inflation units.

To formally assess whether the structural parameters differ across forecast-performance groups, we complement the descriptive analysis with non-parametric tests. For each structural parameter, a Kruskal--Wallis test compares the distributions across the best-, intermediate-, and worst-predicted economies. A Mann--Whitney test is additionally used for the direct comparison between the best- and worst-predicted groups. Since the procedure is repeated across nine structural parameters, Holm-adjusted $p$-values \citep{holm1979} are reported to control for multiple testing. Table~\ref{tab:structural_tests_pi} reports the Holm correction separately for each family of nine tests. The Mann--Whitney statistic refers to the best-predicted group.

\begin{table}[htbp]
    \centering
    \caption{Structural parameters across forecast-performance groups}
    \label{tab:structural_tests_pi}
    \resizebox{\textwidth}{!}{
    \begin{tabular}{lrrrr}
    \toprule \toprule
    Variable & Kruskal--Wallis statistic & Holm-adjusted $p$-value
    & Mann--Whitney statistic & Holm-adjusted $p$-value \\
    \midrule
    $\rho_r$ & 363.95375 & $<0.0001$ & 79692 & $<0.0001$ \\
    $\rho_u$ & 165.36155 & $<0.0001$ & 65696 & $<0.0001$ \\
    $\kappa$ & 4.72445 & 0.31188 & 47912 & 0.34053 \\
    $\phi_\pi$ & 5.10284 & 0.31188 & 40399 & 0.12097 \\
    $\rho_i$ & 43.59875 & $<0.0001$ & 31013 & $<0.0001$ \\
    $\phi_x$ & 4.08100 & 0.31188 & 41590 & 0.32488 \\
    $\sigma_i$ & 0.61290 & 0.73606 & 45928 & 0.66221 \\
    $\sigma_r$ & 19.01540 & 0.00037 & 54161 & $<0.0001$ \\
    $\sigma_u$ & 22.12802 & $<0.0001$ & 35755 & $<0.0001$ \\
    \bottomrule
    \end{tabular}
    }
    \vskip 0.5em
    \begin{minipage}{\textwidth}
        \footnotesize
        \textit{Note}: Kruskal--Wallis tests compare the best-, intermediate-, and worst-predicted economies; Mann--Whitney tests compare the best- and worst-predicted groups. The Mann--Whitney statistic refers to the best-predicted group. All $p$-values are Holm-adjusted within each family of nine tests.
    \end{minipage}
\end{table}

Both tests reject equality across the relevant groups for $\rho_r$, $\rho_u$, $\rho_i$, $\sigma_r$ and $\sigma_u$ at the 5\% level after Holm adjustment. Natural-rate persistence shows the strongest separation ($H=363.95$, $U=79{,}692$). The natural-rate innovation standard deviation also differs across groups, although its standardized contrast is smaller ($-0.327$). These comparisons describe associations among economies selected by their forecast errors.

A possible economic interpretation of this result follows from the structure of the model in Section~\ref{sec:nk}. Recall that $\rho_r$ represents the natural-rate persistence. From equation~\eqref{eq:rn}, a higher $\rho_r$ implies that shocks to the natural rate are more persistent. Through the IS curve, equation~\eqref{eq:is}, this persistence affects the output gap, which in turn feeds into inflation through the Phillips curve, equation~\eqref{eq:nkpc}. It follows that higher natural-rate persistence can generate more persistent inflation dynamics, making past macroeconomic information more informative about future inflation.

Cost-push persistence $\rho_u$ works in the same direction. A more persistent cost-push disturbance, equation~\eqref{eq:u}, enters the Phillips curve directly and makes inflation more persistent. Interest-rate smoothing $\rho_i$ plays a smaller role, consistent with its smaller difference between the best- and worst-predicted groups. The monetary-policy shock enters the policy rule, equation~\eqref{eq:rule}, without a persistent process of its own. It persists only through smoothing, which policy partly offsets by responding to inflation and the output gap. Moreover, $\rho_i$ affects inflation only indirectly, through the response of the interest rate. Its smaller role also reflects our calibration, in which the standard deviation of the monetary-policy shock is on average half that of the other two shocks (Table~\ref{tab:priors}). Applying the TFT to the output gap will give a fuller view of these channels: the natural rate and the interest rate enter the IS curve directly, while the cost-push disturbance reaches the output gap only indirectly, through inflation expectations and the policy response.

\subsection{Benchmarks}
To assess whether the forecasting performance of the TFT reflects information beyond that captured by simpler predictive rules, we compare it with three benchmark specifications. The first is a persistence benchmark, in which inflation at every future horizon is predicted using its most recently observed value:
\[
    \widehat{\pi}^{\mathrm{pers}}_{g,t+h}=\pi_{g,t}.
\]

The second and third benchmarks are pooled linear regressions estimated on the training economies. The first OLS specification includes the contemporaneous values of the three observed macroeconomic variables, $x_t$, $\pi_t$, and $i_t$, together with the structural parameters of each simulated economy. The second specification additionally includes one lag of each observed macroeconomic variable. Cluster-robust standard errors are computed at the economy level in order to account for dependence among observations generated by the same simulated economy \citep{cameron2015cluster}.

These linear benchmarks are particularly relevant in the present application because the underlying New Keynesian model is linear and Gaussian. Therefore, a linear forecasting model represents a relatively demanding benchmark for assessing whether the additional flexibility of the TFT translates into measurable forecasting gains.

We estimate a separate pooled regression at each horizon using all available training origins, $250-h$ per economy for the current specification and $249-h$ for the specification with one lag. Table~\ref{tab:ols_dynamic_pi} reports the latter at $h=1$, using 1,736,000 observations from 7,000 training economies. We cluster standard errors by economy and use two-sided $t$ probabilities with 6,999 degrees of freedom.

\begin{table}[htbp]
    \centering
    \caption{Pooled OLS estimates for one-quarter-ahead inflation forecasting}
    \label{tab:ols_dynamic_pi}
    \small\setlength{\tabcolsep}{4pt}
    \begin{tabular}{lrrrr}
    \toprule \toprule
    Variable & Coefficient & Clustered Std. Error & $p$-value & Signif. \\
    \midrule
    Constant & $-0.00443$ & 0.01377 & 0.74765 &  \\
    $x_t$ & $0.04590$ & 0.00185 & $<0.0001$ & *** \\
    $\pi_t$ & $0.55947$ & 0.01085 & $<0.0001$ & *** \\
    $i_t$ & $0.07917$ & 0.01220 & $<0.0001$ & *** \\
    $x_{t-1}$ & $-0.01545$ & 0.00143 & $<0.0001$ & *** \\
    $\pi_{t-1}$ & $0.02157$ & 0.00393 & $<0.0001$ & *** \\
    $i_{t-1}$ & $0.05804$ & 0.00796 & $<0.0001$ & *** \\
    $\kappa$ & $-0.01658$ & 0.02023 & 0.41242 &  \\
    $\phi_\pi$ & $-0.00090$ & 0.00424 & 0.83179 &  \\
    $\phi_x$ & $-0.00404$ & 0.00380 & 0.28775 &  \\
    $\rho_i$ & $0.00822$ & 0.00879 & 0.35013 &  \\
    $\rho_r$ & $-0.00244$ & 0.01189 & 0.83764 &  \\
    $\rho_u$ & $-0.00253$ & 0.01025 & 0.80507 &  \\
    $\sigma_i$ & $-0.80971$ & 0.87911 & 0.35705 &  \\
    $\sigma_r$ & $0.40019$ & 0.66651 & 0.54825 &  \\
    $\sigma_u$ & $1.40231$ & 0.83851 & 0.09450 & * \\
    \bottomrule
\end{tabular}
    \vskip 0.5em
    \begin{minipage}{\textwidth}
        \footnotesize
        \textit{Note}: *** $p<0.01$, ** $p<0.05$, * $p<0.10$. Standard errors are clustered by simulated economy.
    \end{minipage}
\end{table}

Current inflation has a coefficient of 0.55947. All six current and lagged macroeconomic variables are significant at the 1\% level. The coefficient on the lagged output gap is negative, while the other five coefficients are positive. None of the nine structural coefficients is significant at the 5\% level. Only $\sigma_u$ reaches the 10\% level ($p=0.09450$). The additive specification allows structural parameters to shift the intercept but imposes common slopes on the macroeconomic variables. A parameter can therefore be associated with forecastability across economies even if its additive coefficient is close to zero.

Table~\ref{tab:tft_benchmark_rmse_pi} compares the pooled test RMSE of the TFT with that of the three benchmarks. All four models are evaluated on exactly the same 223 origins in each of the 1,500 test economies, giving 334,500 observations per horizon. We average squared errors across economies and origins before taking the square root.

\begin{table}[htbp]
    \centering
    \caption{Baseline test RMSE of the TFT and benchmark models}
    \label{tab:tft_benchmark_rmse_pi}
    \resizebox{\textwidth}{!}{
    \begin{tabular}{crrrr}
    \toprule \toprule
    Horizon & TFT & Persistence & OLS current variables & OLS current variables + one lag \\
    \midrule
1 & \textbf{1.15355} & 1.29466 & 1.18513 & 1.18359 \\
2 & \textbf{1.35486} & 1.60755 & 1.39569 & 1.39347 \\
3 & \textbf{1.45072} & 1.76549 & 1.48499 & 1.48297 \\
4 & \textbf{1.50677} & 1.86143 & 1.53269 & 1.53100 \\
5 & \textbf{1.54100} & 1.92767 & 1.56409 & 1.56252 \\
6 & \textbf{1.56198} & 1.97939 & 1.58668 & 1.58526 \\
7 & \textbf{1.57716} & 2.01923 & 1.60240 & 1.60120 \\
8 & \textbf{1.58812} & 2.05281 & 1.61493 & 1.61362 \\
    \bottomrule
    \end{tabular}
    }
    \vskip 0.5em
    \begin{minipage}{\textwidth}
        \footnotesize
        \textit{Note}: All four models are evaluated on the same 223 forecast origins in each of the 1,500 test economies.
    \end{minipage}
\end{table}

\begin{figure}[htbp]
    \centering
    \caption{Baseline test RMSE of the TFT and benchmark models across forecast horizons}
    \label{fig:benchmark_rmse_pi}
    \includegraphics[width=0.82\textwidth]{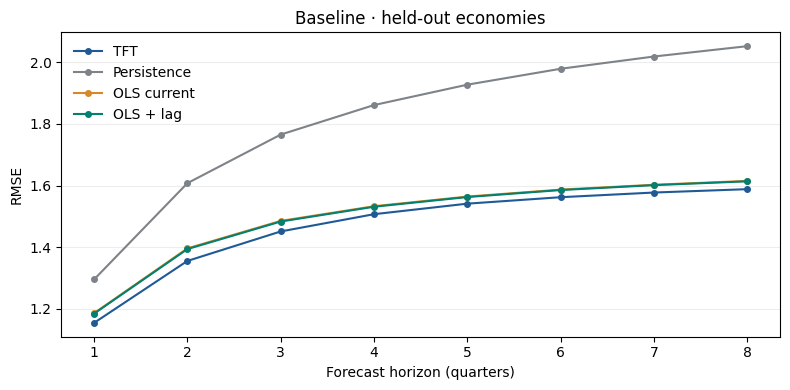}
    \vskip 1em
    \begin{minipage}{\textwidth}
        \footnotesize
        \textit{Note}: The two OLS curves almost entirely overlap.
    \end{minipage}
\end{figure}

Figure~\ref{fig:benchmark_rmse_pi} provides a graphical comparison of forecasting performance across horizons. Forecast errors increase with the prediction horizon for all models, reflecting the increasing difficulty of forecasting inflation further into the future. The persistence benchmark deteriorates substantially more rapidly than the other specifications, while the two pooled OLS models exhibit very similar performance. The TFT consistently attains the lowest RMSE across the forecasting horizons, although its advantage over the linear benchmarks is considerably smaller than its advantage over persistence.

The reduction in RMSE relative to persistence rises from 10.90\% at one quarter to 22.64\% at eight quarters. Relative to the lagged OLS model, the reduction is 2.54\% at one quarter, 1.58\% at four quarters and 1.58\% at eight quarters.

At each horizon we average paired loss differences (TFT minus benchmark) over the 223 origins within each economy. A two-sided $t$-test then uses 1,500 economy-level differences, allowing for dependence across overlapping windows within an economy. We apply Holm's correction across eight horizons separately for each benchmark and loss measure. Inference is conditional on the fitted models. For squared loss, the advantage over persistence is significant at all eight horizons after adjustment. Against both OLS specifications, the TFT has lower mean squared error at every horizon. The differences reach the 5\% level at horizons one through seven before adjustment and at horizons three through five after adjustment. For lagged OLS the adjusted $p$-values at these three horizons are 0.02434, 0.00170 and 0.01064, respectively.

\subsection{Predictive contribution of the structural parameters}
\label{sec:structural_ablation}
How much predictive information do structural parameters add to the observed history of an economy? To address this question, a second TFT is trained from scratch on the baseline panel using the histories of the output gap, inflation and the nominal interest rate. This history-only model retains the time indices and encoder-based normalization but excludes all nine structural parameters. Both models use the same economy split, training seed, 20-quarter encoder, eight-quarter forecast horizon, hidden dimensions, attention heads, quantile loss and training schedule. Removing the structural inputs reduces the number of trainable parameters from 91,313 to 72,251. The comparison therefore includes the change in network size associated with removing these inputs. We use the same baseline checkpoint and test observations as in the benchmark comparison. Matching by economy, forecast origin and horizon yields 2,676,000 forecast pairs.

\begin{table}[htbp]
\centering
\caption{Full versus history-only TFT}
\label{tab:rhor_ablation}
\small
\setlength{\tabcolsep}{3pt}
\begin{tabular}{@{}crrrrrrr@{}}
\toprule \toprule
& \multicolumn{2}{c}{MAE} & \multicolumn{2}{c}{Pooled RMSE} & \multicolumn{2}{c}{Mean NRMSE} & Full wins\\
\cmidrule(lr){2-3}\cmidrule(lr){4-5}\cmidrule(lr){6-7}
$h$ & Full & History & Full & History & Full & History & (\%)\\
\midrule
1 & 0.77385 & 0.78160 & 1.15355 & 1.16333 & 0.83838 & 0.84607 & 80.87\\
2 & 0.88029 & 0.88766 & 1.35486 & 1.35441 & 0.93355 & 0.94144 & 79.27\\
3 & 0.91969 & 0.92571 & 1.45072 & 1.43958 & 0.96429 & 0.97110 & 76.27\\
4 & 0.93922 & 0.94359 & 1.50677 & 1.48916 & 0.97798 & 0.98350 & 71.87\\
5 & 0.95089 & 0.95415 & 1.54100 & 1.52400 & 0.98599 & 0.99045 & 69.67\\
6 & 0.95893 & 0.96196 & 1.56198 & 1.54901 & 0.99141 & 0.99510 & 65.60\\
7 & 0.96439 & 0.96736 & 1.57716 & 1.56745 & 0.99514 & 0.99832 & 64.67\\
8 & 0.96834 & 0.97135 & 1.58812 & 1.58299 & 0.99801 & 1.00084 & 62.20\\
\midrule
All & 0.91945 & 0.92417 & 1.47332 & 1.46469 & 0.96059 & 0.96585 & 78.07\\
\bottomrule
\end{tabular}
\vskip 0.5em
\begin{minipage}{\linewidth}
    \footnotesize
    \textit{Note}: Full wins is the share of baseline test economies with lower NRMSE under the full TFT. History denotes the history-only TFT. Each horizon includes 334,500 paired forecasts. The last row pools all errors for MAE and RMSE, averages NRMSE across economies and horizons, and compares each economy's eight-horizon average NRMSE.
\end{minipage}
\end{table}

Table~\ref{tab:rhor_ablation} shows that the full TFT achieves lower MAE and lower mean NRMSE at every horizon. Across all horizons, the reductions relative to the history-only model are 0.51\% and 0.54\%, respectively. The share of economies with lower NRMSE under the full model declines steadily from 80.87\% at one quarter to 62.20\% at eight quarters.

Pooled RMSE gives a different ranking. The full TFT reduces RMSE by 0.84\% at one quarter, but the history-only model has lower RMSE at horizons two through eight. Pooling all errors gives the full TFT an RMSE 0.59\% higher than that of the history-only model. Large absolute errors carry greater weight in pooled RMSE. Mean NRMSE instead scales each economy's error by its inflation variability before averaging across economies. In the paired squared-loss tests, only the one-quarter difference is significant after Holm adjustment ($p<0.0001$). The higher pooled RMSE of the full model at longer horizons therefore warrants a cautious interpretation.

To measure how widely the gains are distributed, define the paired difference for economy $g$ as
\[
  \Delta_g = \frac{1}{8}\sum_{h=1}^{8}
  \left(\mathrm{NRMSE}^{\mathrm{History}}_{g,h}
       -\mathrm{NRMSE}^{\mathrm{Full}}_{g,h}\right).
\]
The full TFT improves average normalized accuracy in 1,171 of the 1,500 test economies (78.07\%). The remaining 329 favor the history-only model, with no ties. The mean difference is 0.00526 and the median is 0.00393. A two-sided exact sign test rejects equal win probabilities ($p<0.0001$). The test treats each simulated economy as one independent unit and conditions on the fitted models. It measures the frequency of gains and does not establish robustness to different training seeds.

\begin{figure}[htbp]
\centering
\caption{Differences in average NRMSE across baseline test economies}
\label{fig:history_nrmse_gap}
\includegraphics[width=\linewidth]{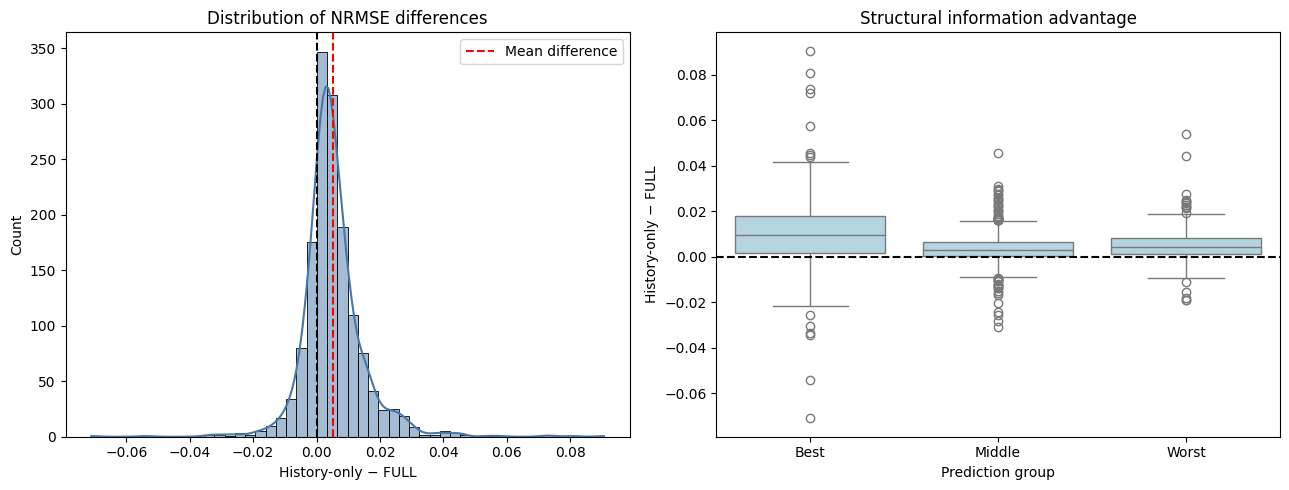}
\vskip 1em
\begin{minipage}{\textwidth}
    \footnotesize
    \textit{Note}: Positive values favor the full TFT. The black dashed lines mark zero and the red line marks the mean difference. The right panel groups economies by the average of the two models' scores.
\end{minipage}
\end{figure}

Figure~\ref{fig:history_nrmse_gap} separates the frequency of improvement from its magnitude. For this descriptive comparison, the best and worst groups contain the lowest and highest quintiles of the joint score, respectively (300 economies each). The middle group contains the remaining 900 economies. The largest mean gain occurs in the best group (0.01043), compared with 0.00359 in the middle and 0.00509 in the worst group. The worst group has the highest share of positive differences (81.67\%). The two models nevertheless rank economies similarly. The Spearman correlation between their average NRMSE rankings is 0.9559. When each model defines its own performance groups, 1,326 economies (88.40\%) remain in the same group. Explicit structural information thus yields small normalized gains for a large majority of economies while leaving the overall ranking largely intact.

\subsection{Natural-rate persistence within the baseline}
\label{sec:within_rho}
Section~\ref{sec:heterogeneity} groups economies by forecast error. We now reverse the grouping criterion and divide all 1,500 baseline test economies at the sample median of $\rho_r$ (0.81045, rounded). The 750 economies at or below the median form the Lower group and the remaining 750 form the Upper group. Both use the same fitted full TFT. The split uses one parameter value per economy, so each economy enters once.

\begin{table}[htbp]
\centering
\caption{Baseline test performance by natural-rate persistence}
\label{tab:median_rho}
\begin{tabular}{lrr}
\toprule \toprule
Measure & Lower & Upper \\
\midrule
Mean $\rho_r$ & 0.72092 & 0.88196 \\
Mean first-order inflation autocorrelation & 0.44433 & 0.56414 \\
Mean NRMSE at $h=1$ & 0.88154 & 0.79522 \\
Mean NRMSE at $h=4$ & 0.99895 & 0.95700 \\
Mean NRMSE at $h=8$ & 1.00486 & 0.99116 \\
Mean eight-horizon NRMSE & 0.98196 & 0.93923 \\
Median eight-horizon NRMSE & 0.98771 & 0.96287 \\
Pooled MAE & 0.87139 & 0.96751 \\
Pooled RMSE & 1.54250 & 1.40072 \\
\bottomrule
\end{tabular}
\vskip 0.5em
\begin{minipage}{\textwidth}
    \footnotesize
    \textit{Note}: Each group contains 750 economies.
\end{minipage}
\end{table}

The Upper group has lower mean NRMSE at every horizon (Table~\ref{tab:median_rho}). The gap narrows from 0.08632 at one quarter to 0.01370 at eight quarters. Across horizons, the Upper group's mean NRMSE is 4.35\% lower. A two-sided Mann--Whitney test on the 1,500 economy-level averages gives $U=424{,}915$ for Lower ($p<0.0001$, rank-biserial correlation 0.511). All eight horizon-specific tests remain significant after Holm adjustment ($p<0.0001$). The Upper group also has lower pooled RMSE but higher pooled MAE. The ordering thus depends on how errors are weighted.

\begin{figure}[htbp]
\centering
\caption{Baseline test economies grouped by $\rho_r$}
\label{fig:median_rho}
\includegraphics[width=.48\linewidth]{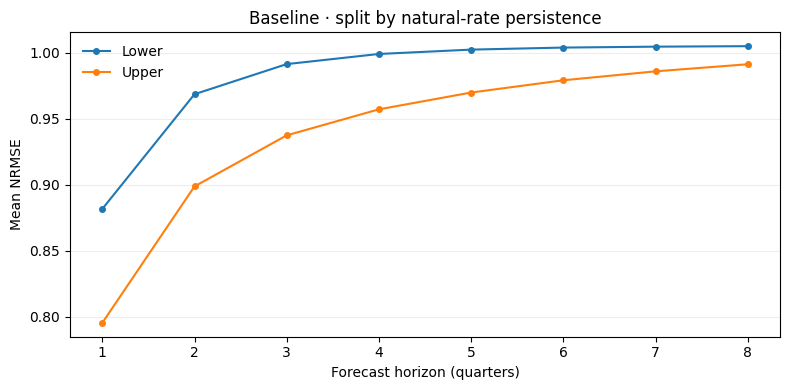}\hfill
\includegraphics[width=.50\linewidth]{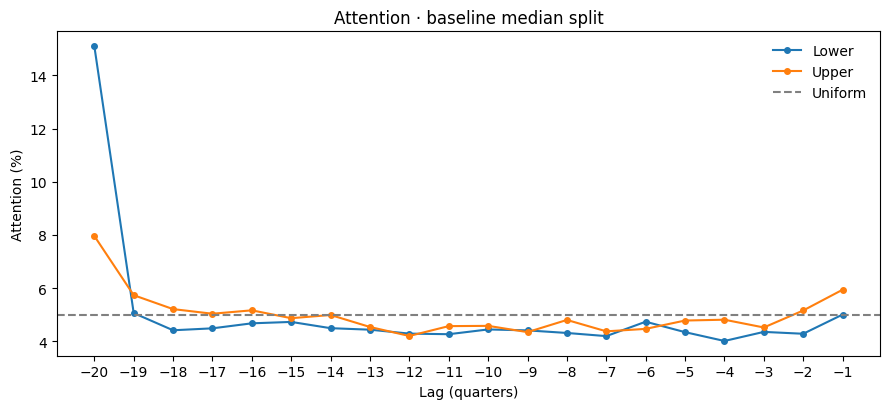}
\vskip 1em
\begin{minipage}{\textwidth}
    \footnotesize
    \textit{Note}: The left panel shows mean NRMSE by forecast horizon. The right panel shows attention for the first forecast quarter, using two windows per economy.
\end{minipage}
\end{figure}

The five oldest observations receive 33.73\% of encoder attention in Lower and 29.10\% in Upper (Figure~\ref{fig:median_rho}). The difference is concentrated at lag $-20$ (15.10\% versus 7.96\%). The output gap has the largest encoder weight in both groups (37.67\% and 38.66\%). Thus the lower normalized errors in Upper occur alongside less attention to the oldest observations in this fitted network. The groups can differ in other characteristics as well, so the comparison does not isolate a causal effect of $\rho_r$.

\subsection{Shifting the distribution of natural-rate persistence} \label{sec:robustness_rhor}
Section~\ref{sec:within_rho} holds the fitted network fixed. We next ask whether the ordering of normalized errors persists when we shift the distribution of $\rho_r$ in the data-generating process (DGP) and train a separate network for each population.

The prior mean of $\rho_r$ shifts from its baseline value of 0.80 to 0.70 (Low) or 0.90 (High), a change of one baseline standard deviation in each direction. Both $\beta$ and $\sigma$ remain fixed, and the distributions of all other parameters remain unchanged. Each alternative specification generates 10,000 new parameter vectors and 250 quarterly observations per economy. The distributions of the two populations overlap. We reserve Low and High for these simulated populations and Lower and Upper for the two halves of the baseline test sample.

A separate full TFT is fitted in each population using 7,000 training economies and 1,500 validation economies. Each model has 91,313 trainable parameters, a 20-quarter encoder and an eight-quarter forecast horizon. Each fitted model is evaluated on the 1,500 test economies from its own population, with 223 forecast origins per economy. The resulting 334,500 predictions per horizon include overlapping windows. This comparison combines changes in the simulated population with differences between the fitted networks. The baseline forecasts are the same full-model test forecasts reported in Table~\ref{tab:rhor_ablation}.

\begin{table}[htbp]
\centering
\caption{Realized persistence parameters and inflation dynamics by DGP}
\label{tab:rhor_design}
\small
\begin{tabular}{@{}lrrr@{}}
\toprule \toprule
Statistic & Low & Baseline & High \\
\midrule
Mean $\rho_r$ & 0.7015 & 0.8008 & 0.8998 \\
Standard deviation of $\rho_r$ & 0.0999 & 0.0998 & 0.1003 \\
Mean $\rho_u$ & 0.4994 & 0.5005 & 0.4984 \\
Mean $\rho_i$ & 0.7000 & 0.6994 & 0.7002 \\
\midrule
Median inflation standard deviation & 0.8659 & 0.9792 & 1.5094 \\
Median inflation autocorrelation at lag 1 & 0.4459 & 0.5012 & 0.6685 \\
\bottomrule
\end{tabular}
\vskip 0.5em
\begin{minipage}{\linewidth}
    \footnotesize
    \textit{Note}: The first four rows use all 10,000 parameter draws per scenario. The last two report medians across the 1,500 test economies, using each quarterly observation once.
\end{minipage}
\end{table}

\begin{figure}[htbp]
\centering
\caption{Inflation forecasts on the three test panels}
\label{fig:rhor_accuracy}
\includegraphics[width=\linewidth]{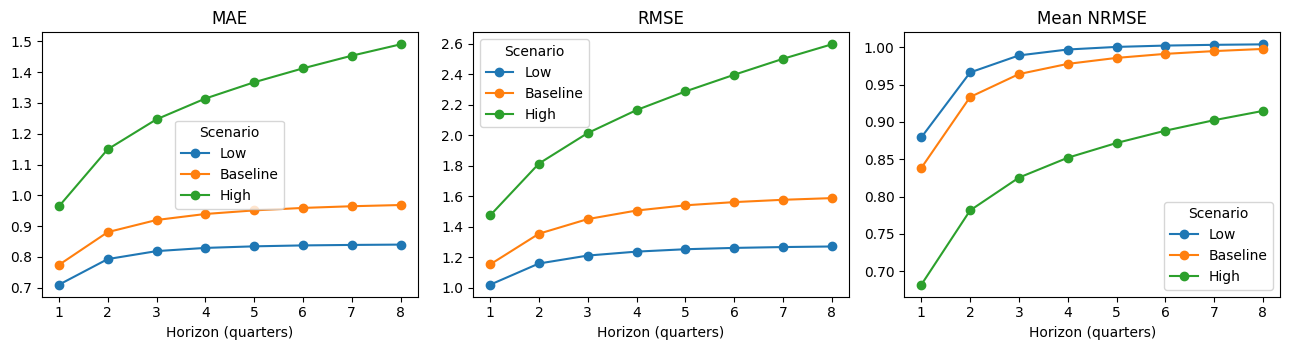}
\vskip 1em
\begin{minipage}{\textwidth}
    \footnotesize
    \textit{Note}: MAE and RMSE pool all forecast errors at each horizon. Mean NRMSE gives equal weight to each economy after scaling its RMSE by its own inflation standard deviation.
\end{minipage}
\end{figure}

Table~\ref{tab:rhor_design} confirms that the realized means closely track the intended shifts. Inflation becomes both more persistent and more volatile. The first property can make past observations more informative, while the second can increase the magnitude of forecast errors. The analysis therefore examines absolute errors, errors relative to inflation variability and gains over a forecast that carries the last observation forward. Figure~\ref{fig:rhor_accuracy} shows that the ranking depends on the measure of accuracy. High has the largest pooled MAE and RMSE at every horizon, yet the lowest mean economy-level NRMSE. At one quarter, for example, RMSE rises from 1.0206 in Low to 1.4746 in High, while mean NRMSE falls from 0.8794 to 0.6816.

\begin{table}[htbp]
\centering
\caption{Relative inflation forecast accuracy and gains over persistence on the test panels}
\label{tab:rhor_accuracy}
\small
\setlength{\tabcolsep}{4pt}
\begin{tabular}{@{}crrrrrr@{}}
\toprule \toprule
& \multicolumn{3}{c}{Mean NRMSE} & \multicolumn{3}{c}{RMSE reduction (\%)}\\
\cmidrule(lr){2-4}\cmidrule(l){5-7}
$h$ & Low & Baseline & High & Low & Baseline & High\\
\midrule
1 & 0.8794 & 0.8384 & 0.6816 & 12.50 & 10.90 & 7.15\\
2 & 0.9665 & 0.9335 & 0.7814 & 18.83 & 15.72 & 10.12\\
3 & 0.9893 & 0.9643 & 0.8253 & 22.12 & 17.83 & 11.19\\
4 & 0.9973 & 0.9780 & 0.8520 & 23.88 & 19.05 & 11.43\\
5 & 1.0007 & 0.9860 & 0.8718 & 25.02 & 20.06 & 11.32\\
6 & 1.0025 & 0.9914 & 0.8883 & 25.96 & 21.09 & 11.06\\
7 & 1.0035 & 0.9951 & 0.9024 & 26.67 & 21.89 & 10.81\\
8 & 1.0042 & 0.9980 & 0.9149 & 27.17 & 22.64 & 10.60\\
\bottomrule
\end{tabular}
\vskip 0.5em
\begin{minipage}{\linewidth}
    \footnotesize
    \textit{Note}: The last three columns report $100(1-\mathrm{RMSE}_{\mathrm{TFT}}/\mathrm{RMSE}_{\mathrm{pers}})$ within each scenario. The persistence forecast equals inflation at the forecast origin for all $h$.
\end{minipage}
\end{table}

Averaging equally over horizons, mean NRMSE is 0.9804 in Low, 0.9606 in the baseline and 0.8397 in High. The changes relative to the baseline are asymmetric. Shifting the prior mean down raises normalized error by 0.0198, while shifting it up reduces error by 0.1209. In Low, mean NRMSE reaches approximately one by the fourth quarter. In High it remains below 0.92 even at eight quarters.

The TFT improves on persistence at every horizon in each population (Table~\ref{tab:rhor_accuracy}). At eight quarters the gain is 27.17\% in Low and 10.60\% in High. The smaller gain in High is consistent with the greater predictive value of the last observation when inflation is persistent. The evidence thus supports the proposed ordering for volatility-normalized errors. It also shows why the same ordering need not hold for the incremental gain over persistence.

\paragraph{Pooled linear forecasts across populations} We re-estimate both direct OLS specifications on the training economies of each population. Each regression and its corresponding TFT are evaluated on the same test observations. Table~\ref{tab:dgp_ols} compares the mean of economy-level NRMSE across all eight horizons.

\begin{table}[htbp]
\centering
\caption{Mean test NRMSE and TFT gains relative to pooled OLS}
\label{tab:dgp_ols}
\begin{tabular}{lrrr}
\toprule \toprule
Measure & Low & Baseline & High \\
\midrule
TFT & 0.98044 & 0.96059 & 0.83972 \\
OLS, current variables & 0.99365 & 0.98536 & 1.02179 \\
OLS, current variables and one lag & 0.99297 & 0.98422 & 0.97063 \\
\midrule
Gain over current OLS (\%) & 1.33 & 2.51 & 17.82 \\
Gain over lagged OLS (\%) & 1.26 & 2.40 & 13.49 \\
\bottomrule
\end{tabular}
\vskip 0.5em
\begin{minipage}{.90\linewidth}
    \footnotesize
    \textit{Note}: For each benchmark, the gain is $100(1-M_{\mathrm{TFT}}/M_{\mathrm{OLS}})$, where $M$ averages NRMSE equally over economies and horizons. Gains use unrounded values.
\end{minipage}
\end{table}

The gain over lagged OLS rises from 1.26\% in Low to 13.49\% in High. The lagged regression also improves in normalized terms across these populations, but its mean NRMSE falls by only 0.02234, compared with 0.14072 for the TFT. In High, adding a lag reduces OLS error considerably, yet a gap remains. Both regressions impose common macroeconomic slopes across economies and the TFT observes a longer history. The comparison cannot separate the contribution of longer histories from that of interactions between structural parameters and observed dynamics.

\begin{figure}[htbp]
\centering
\caption{Characteristics of the extreme forecast-performance quintiles}
\label{fig:rhor_profiles}
\includegraphics[width=\linewidth]{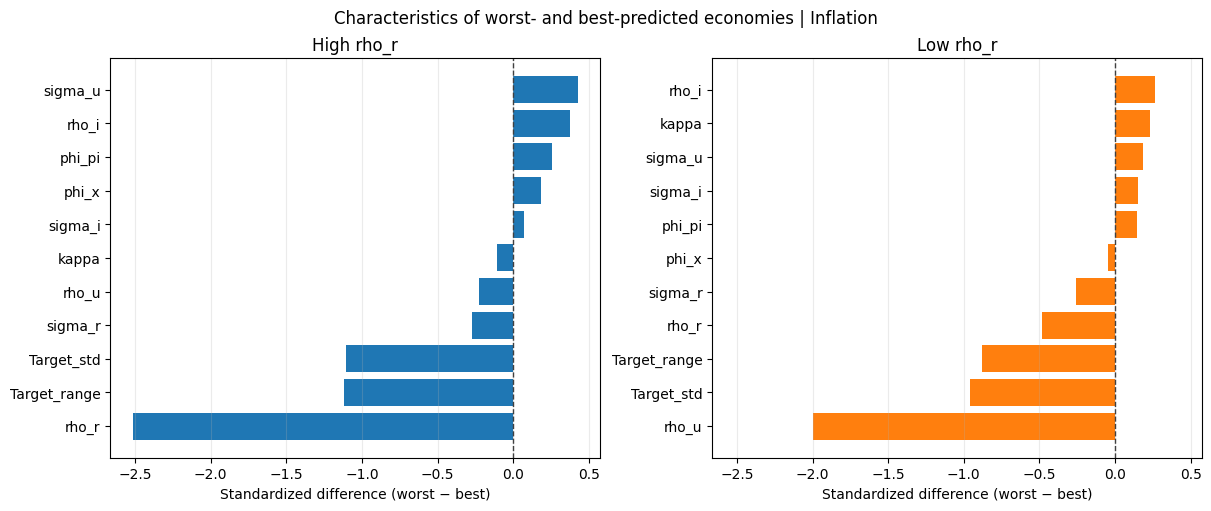}
\vskip 1em
\begin{minipage}{\textwidth}
    \footnotesize
    \textit{Note}: Each panel orders characteristics by their signed standardized difference, computed as the worst-group mean minus the best-group mean divided by the pooled within-group standard deviation.
\end{minipage}
\end{figure}

\paragraph{Heterogeneity within each simulated population} Within each test panel, economies are ranked by their average NRMSE over the eight horizons. The Spearman correlation between $\rho_r$ and this score is $-0.172$ in Low, $-0.529$ in the baseline and $-0.824$ in High. The corresponding correlations for cost-push persistence $\rho_u$ are $-0.626$, $-0.351$ and $-0.036$. The association with interest-rate smoothing $\rho_i$ is relatively weak and positive across all three populations (0.114, 0.189 and 0.116, respectively). Figure~\ref{fig:rhor_profiles} compares the 300 economies in the lowest error quintile with the 300 in the highest error quintile within each alternative DGP. In Low, the largest separation concerns $\rho_u$, which averages 0.650 in the best group and 0.391 in the worst. In High, the largest separation concerns $\rho_r$, with corresponding means of 0.986 and 0.793.

\begin{figure}[htbp]
\centering
\caption{The same quintile contrasts on a common scale}
\label{fig:rhor_effects}
\includegraphics[width=0.96\linewidth]{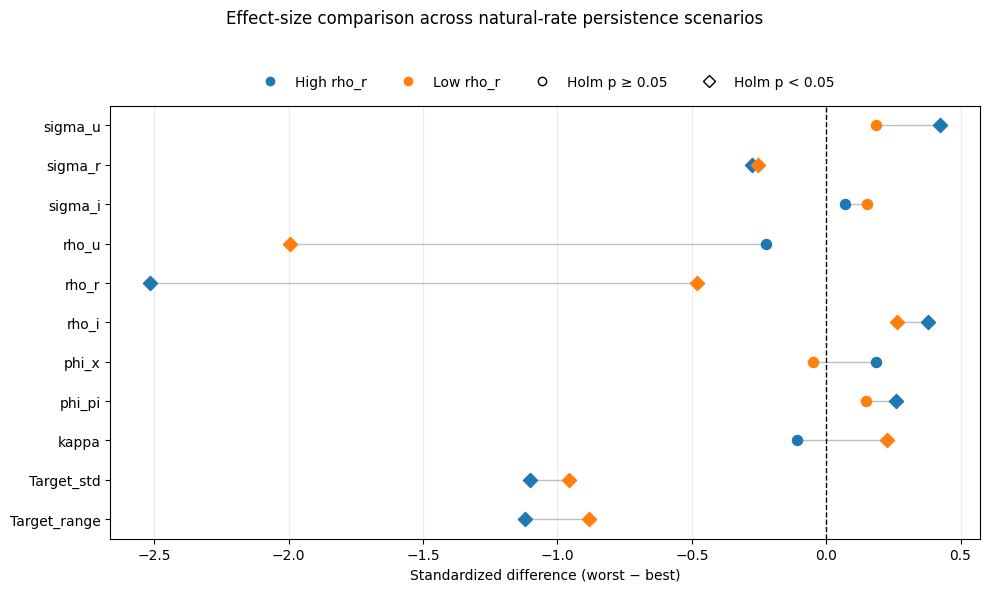}
\vskip 1em
\begin{minipage}{\textwidth}
    \footnotesize
    \textit{Note}: Diamonds indicate two-sided Mann--Whitney tests with Holm-adjusted $p<0.05$. Adjustment covers nine structural parameters and two inflation statistics within each scenario. The latter use realized targets pooled over overlapping forecast windows.
\end{minipage}
\end{figure}

Figure~\ref{fig:rhor_effects} aligns the characteristics across scenarios. The standardized difference for $\rho_u$ is $-1.9952$ in Low (adjusted $p<0.0001$) and $-0.2249$ in High (adjusted $p=0.0637$). For $\rho_r$ it is $-0.4815$ in Low and $-2.5160$ in High (both adjusted $p<0.0001$). The tests compare the two quintiles within each scenario. A difference in significance across panels does not establish that the two effect sizes differ significantly.

These differences follow from the structure of the model. Both the natural rate and the cost-push disturbance move inflation, and their innovations have the same prior mean standard deviation (Table~\ref{tab:priors}). Which one dominates depends on persistence. Because inflation depends on expected future inflation, equation~\eqref{eq:nkpc}, a shock that lasts has a larger effect on inflation than one that dies out. In Low, where the prior mean of $\rho_r$ is 0.70, about a quarter of a natural-rate shock remains after four quarters ($0.7^4 \approx 0.24$). The natural rate then moves inflation little, the cost-push disturbance drives most of its variation, and economies differ in forecastability mainly through $\rho_u$. In High, where the prior mean is 0.90, about two thirds remain ($0.9^4 \approx 0.66$). The natural rate then moves inflation for longer, takes over, and economies differ mainly through $\rho_r$.

\begin{figure}[htbp]
\centering
\caption{Lowest and highest one-quarter NRMSE in the Low and High test panels}
\label{fig:rhor_ranks}
\includegraphics[width=0.96\linewidth]{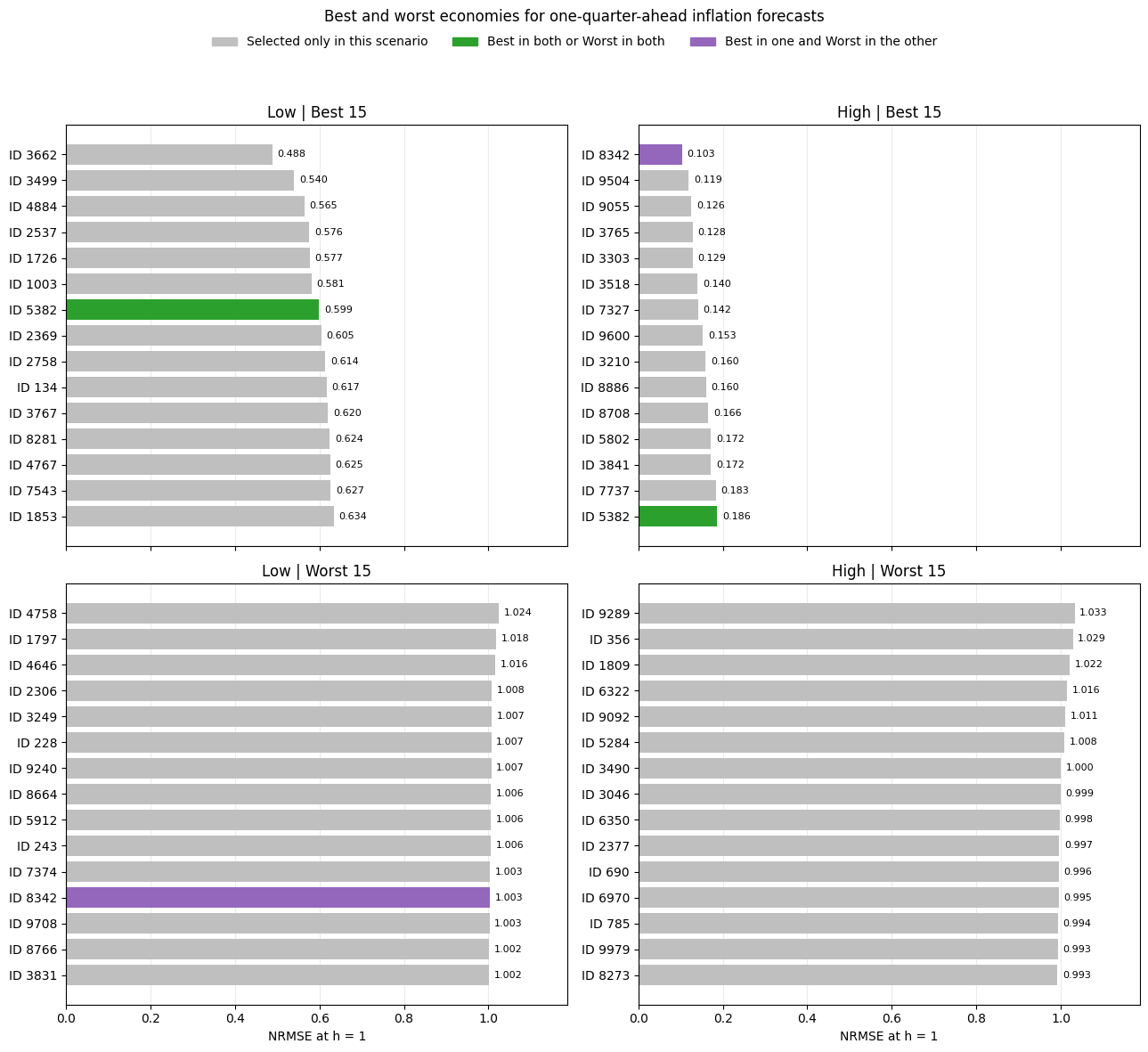}
\vskip 1em
\begin{minipage}{\textwidth}
    \footnotesize
    \textit{Note}: Each list shows the 15 lowest or 15 highest values. Colors indicate repeated numerical identifiers across lists. Each identifier is local to its simulated population.
\end{minipage}
\end{figure}

For a closer look at short-run predictability, Figure~\ref{fig:rhor_ranks} ranks economies using only $h=1$. The 15 lowest errors range from 0.103 to 0.186 in High and from 0.488 to 0.634 in Low. The upper tails are much closer. Although the panels share the same numerical identifiers, none of the 10,000 Low--High pairs shares the full parameter vector. For example, ID 8342 appears among the highest errors in Low and the lowest in High. This overlap cannot be interpreted as a change in the performance of a single economy.

\begin{figure}[htbp]
\centering
\caption{Encoder attention for the first forecast quarter}
\label{fig:rhor_attention}
\includegraphics[width=\linewidth]{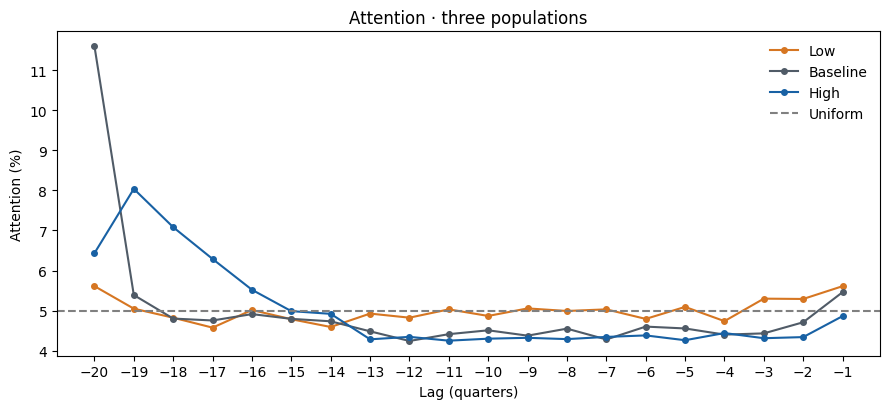}
\vskip 1em
\begin{minipage}{\textwidth}
    \footnotesize
    \textit{Note}: Lag $-1$ is the most recent observed quarter and lag $-20$ the oldest. Each profile sums to 100\%.
\end{minipage}
\end{figure}

\paragraph{Attention and variable selection across populations} We use the same pairs of economy identifier and forecast origin across the three panels. For one-quarter forecasts, the five oldest observations receive 25.07\% of encoder attention in Low, 31.46\% in the baseline and 33.36\% in High (Figure~\ref{fig:rhor_attention}). Uniform attention would allocate 25\%. High peaks at lag $-19$ (8.04\%). This ordering reverses the within-baseline comparison in Figure~\ref{fig:median_rho}. The cross-population comparison changes both the data and the fitted network. Attention alone cannot establish whether a shorter encoder would preserve forecast accuracy in Low.

Inflation has the largest encoder weight in Low (40.12\%), followed by the output gap (29.73\%). The output gap ranks first in the baseline (38.16\%) and High (39.93\%). In High, inflation receives 27.01\%. Within the decoder, the relative time index receives 89.29\%, 91.97\% and 93.60\% in Low, the baseline and High, respectively.

\begin{figure}[htbp]
\centering
\caption{Static variable selection weights}
\label{fig:rhor_static}
\includegraphics[width=0.82\linewidth]{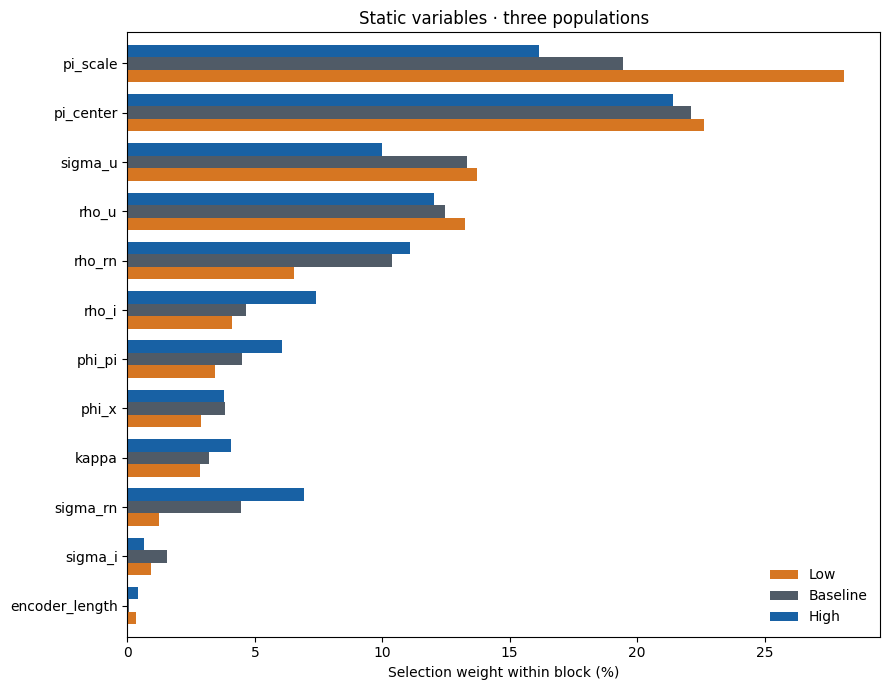}
\vskip 1em
\begin{minipage}{\textwidth}
    \footnotesize
    \textit{Note}: The center and scale of inflation summarize the encoder window. The remaining inputs include the nine structural parameters and encoder length.
\end{minipage}
\end{figure}

The static selection weight on $\rho_r$ rises from 6.52\% in Low to 10.37\% in the baseline and 11.09\% in High (Figure~\ref{fig:rhor_static}). The weight on $\rho_u$ changes less (13.25\%, 12.45\% and 12.03\%). The rising weight on $\rho_r$ matches the larger role of the natural rate in High. The similar weights in High motivate a direct comparison of forecast sensitivity to each input.

\paragraph{Permutation sensitivity} For the Low and High TFTs, one parameter at a time is permuted across test economies. Its reassigned value remains fixed throughout each economy's history. The observed macroeconomic paths, the remaining inputs and the trained weights remain unchanged. For parameter $j$ and horizon $h$, the percentage change in pooled RMSE is
\[
  \Delta_{j,h}=100\left(
  \frac{\mathrm{RMSE}_{h}^{\mathrm{perm}(j)}}{\mathrm{RMSE}_{h}^{\mathrm{original}}}-1
  \right).
\]
Positive values indicate that disrupting the link between the supplied parameter and the observed history worsens forecast accuracy.

\begin{figure}[htbp]
\centering
\caption{Change in test RMSE after permuting a persistence parameter}
\label{fig:rhor_permutation}
\includegraphics[width=\linewidth]{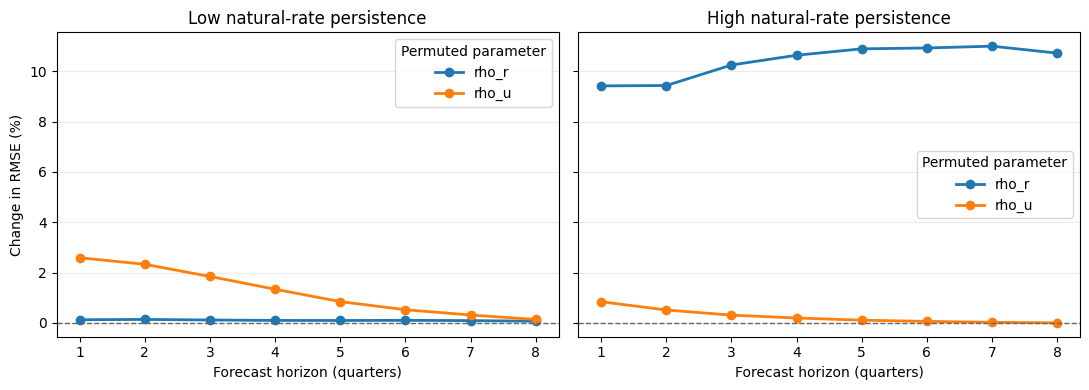}
\vskip 1em
\begin{minipage}{\textwidth}
    \footnotesize
    \textit{Note}: Natural-rate and cost-push persistence are permuted separately. Each curve uses one permutation with seed 42. The vertical scale is common to both panels.
\end{minipage}
\end{figure}

Figure~\ref{fig:rhor_permutation} shows a reversal in the relative sensitivity of the two models. In Low, permuting $\rho_u$ raises one-quarter RMSE by 2.587\%, compared with 0.125\% for $\rho_r$. The effect of permuting $\rho_u$ falls to 0.136\% by quarter eight. In High, permuting $\rho_r$ raises RMSE by 9.415\% at one quarter and 10.718\% at eight quarters. Permuting $\rho_u$ raises one-quarter RMSE by only 0.839\% and has virtually no effect at eight quarters. These changes measure reliance on a supplied input in a fitted network. A shuffled parameter can be inconsistent with the history generated by the original economy. The exercise therefore differs from simulating a new equilibrium path after a structural change. With one shuffle per input, the estimates are descriptive and carry no permutation-based significance levels.

Taken together, the results suggest that the TFT uses information about the persistence of the two latent shocks differently across economic environments. The New Keynesian model accounts for this pattern. Inflation is more predictable when the shocks that move it last longer, because their past effects carry information about future inflation. Which shock matters most depends on the environment: cost-push persistence in Low, natural-rate persistence in the baseline and in High. The distinction is clearest in High, where $\rho_r$ separates the extreme forecast groups and disrupting its value materially impairs forecasts. The baseline comparison shows a more modest benefit from supplying all structural inputs when the alternative model can learn from the same observed histories. These exercises address different populations and different questions. 

\section{Conclusion} \label{sec:conclusion}
We have asked whether a TFT can learn economically meaningful relationships from data generated by a New Keynesian model. On economies not seen during training, the TFT forecasts inflation more accurately than persistence at every horizon, with RMSE reductions rising from 10.90\% at one quarter to 22.64\% at eight quarters. Its advantage over pooled linear regressions is smaller: 2.54\% at one quarter relative to the lagged specification, and significant after adjustment only at horizons three to five.

The results distinguish the predictability of inflation from the value of supplying structural parameters. Under a single baseline TFT, economies above the median of natural-rate persistence have lower normalized errors at every horizon. When we shift the distribution of persistence and refit the models, the normalized advantage of the TFT over lagged pooled OLS is largest in High. In that population inflation is also more volatile, and errors in inflation units are larger.

Explicit structural information provides a small gain in the baseline experiment. It improves average normalized accuracy in 78.07\% of economies, but the mean reduction is only 0.54\% and pooled RMSE increases slightly. The distinction matters because a network may infer persistent dynamics from observed histories even when structural parameters are omitted.

The patterns identified by the TFT are largely consistent with the mechanisms of the model. Among the structural parameters, the network gives the largest weights to the standard deviation and persistence of the cost-push disturbance, which enters the Phillips curve directly, followed by natural-rate persistence, which reaches inflation through the output gap. The model also explains which parameters matter for forecastability. Because inflation depends on expected future inflation, a shock that lasts moves it more and makes its past more informative about its future. When natural-rate shocks die out quickly, economies differ in forecastability mainly through cost-push persistence. When they last, natural-rate persistence takes over, and the fitted networks rely more on it, as the selection weights and the permutation exercise show. Attention is harder to interpret: in the baseline it concentrates on the oldest quarters of the input window, and the direction of its differences across groups is not stable. Since the data come from the model, the exercise cannot uncover mechanisms outside it. What it brings out is a property of the model that is not visible from its equations alone: which structural parameters shape the predictability of inflation, and how this changes with the environment.

The evidence covers inflation, one training seed, a 20-quarter encoder and one permutation per input in each alternative population.  It also comes from a small linear and Gaussian model, in which linear benchmarks are particularly demanding. Further work should vary training seeds and encoder lengths, shift the distributions of $\rho_u$ and $\rho_i$ separately, and repeat the exercise for the output gap and the interest rate. Comparing forecasts with the conditional mean implied by the model under a matched information set would clarify how much of the attainable squared-error reduction remains unexplained. Richer models, for example with nonlinearities, would show whether the flexibility of the TFT brings larger gains.


\bibliographystyle{elsarticle-harv}
\bibliography{references}

\end{document}